\documentclass[aps,prd,showpacs,onecolumn,preprintnumbers,notitlepage,
nofootinbib,tightenlines,10pt]{revtex4-1}
\usepackage{amsmath,bm}
\usepackage{times}
\usepackage{amsfonts}
\usepackage{amssymb}
\usepackage{braket}
\usepackage{color,graphicx}
\usepackage{epstopdf}
\usepackage{latexsym}
\usepackage[dvipsnames]{xcolor}
\usepackage{slashed}
\usepackage{CJK,upgreek,fancyhdr}
\usepackage{float}
\usepackage{multirow}
\usepackage{hyperref}
\hypersetup{colorlinks,citecolor=nicegreen,linkcolor=nicered,urlcolor=RoyalBlue}
\usepackage{enumitem}
\usepackage{natbib}
\usepackage{relsize}
\usepackage[left=2.5cm,right=2.5cm,top=2.0cm,bottom=2.5cm]{geometry}
\newcommand{\beq}{\begin{eqnarray}}
\newcommand{\eeq}{\end{eqnarray}}
\newcommand{\non}{\nonumber\\ }

\def\lsim{ {\ \lower-1.2pt\vbox{\hbox{\rlap{$<$}\lower6pt\vbox{\hbox{$\sim$}
}}}\ } }
\def\gsim{ {\ \lower-1.2pt\vbox{\hbox{\rlap{$>$}\lower6pt\vbox{\hbox{$\sim$}
}}}\ } }

\def \jhep{ J. High Energy Phys.  }

\definecolor{Red}{rgb}{1.,0.,0.}
\definecolor{Blue}{rgb}{0.,0.,1.}
\definecolor{RoyalBlue}{rgb}{0.0, 0.14, 0.4}
\definecolor{nicered}{rgb}{0.7,0.1,0.2}
\definecolor{nicegreen}{rgb}{0.1,0.4,0.2}

\newcommand{\Rlue}[1]{{\color{RoyalBlue}{#1}}}
\def\orcid#1{\kern .08em\href{https://orcid.org/#1}{\includegraphics[keepaspectratio,width=0.4em]{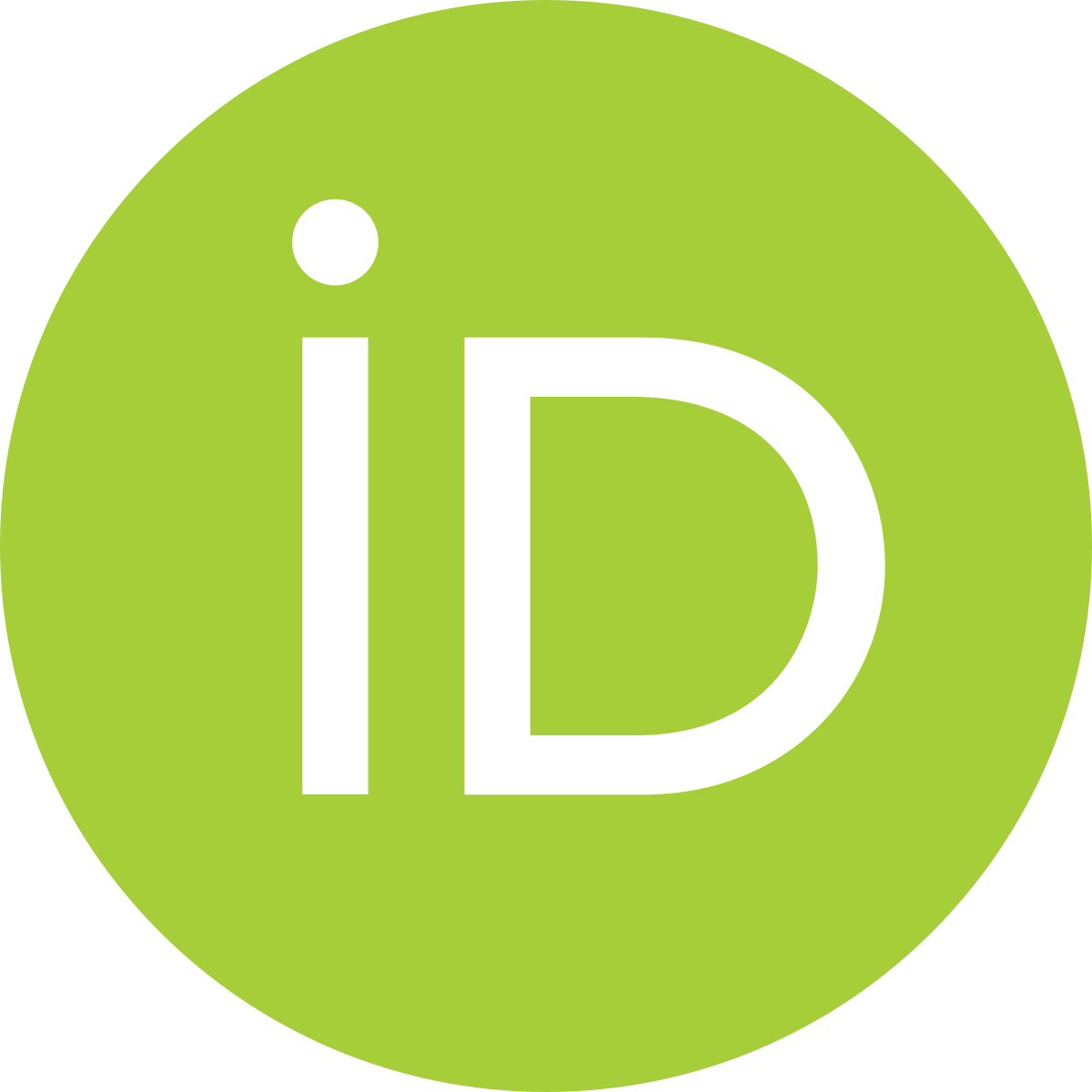}}}

\begin{document}
\begin{CJK*}{GB}{gbsn}
\title{\boldmath
$B_s^0 \to J/\psi \pi^0$ and four-state $\pi^0-\eta-\eta^{\prime}-G$ mixing}
\author{Junyi~Zhao$^\Rlue{\orcid{0009-0007-4501-208X}}$}
\email
[ Electronic address: ]
{jyzhao@jsnu.edu.cn}

\author{Jianing~Yi$^\Rlue{\orcid{0009-0003-4934-2618}}$}

\author{Xin~Liu$^\Rlue{\orcid{0000-0001-9419-7462}}$}
\email
[ Electronic address: ]
{liuxin@jsnu.edu.cn}

\affiliation{
Department of Physics,
\href{https://ror.org/051hvcm98}{Jiangsu Normal University},
Xuzhou 221116, China
}

\author{Zhen-Jun~Xiao$^\Rlue{\orcid{0000-0002-4879-209X}}$}

\affiliation{Department of Physics and Institute of Theoretical Physics,
\href{https://ror.org/036trcv74}{Nanjing Normal University},
Nanjing 210023, China
}


\date{\today{}}

\begin{abstract}

Motivated by the experimental upper limit on the branching ratio of $B_s^0
\to J/\psi \pi^0$, in association with the improved measurements of
$B_d^0 \to J/\psi (\pi^0, \eta, \eta^\prime)$ and $B_s^0 \to J/\psi
(\eta, \eta^\prime)$, we thoroughly study the decay $B^0 \to J/\psi P$
by formulating a mixing system of four states $\pi^0-\eta-\eta^\prime-G$.
Here, $B^0$ stands for the $B_d^0$ and $B_s^0$ mesons, $P$ represents a
pseudoscalar meson $\pi^0$, $\eta$, or $\eta^\prime$, and $G$ denotes
the physical pseudoscalar glueball.
The branching ratios and typical relative ratios of $B^0 \to J/\psi P$
evaluated in the improved perturbative QCD formalism comply globally
with the nontrivial constraints of current measurements within
uncertainties, for a gluonic mixing angle $\varphi_G \sim 30^\circ$.
The branching ratio of $B_s^0 \to J/\psi \pi^0$ is then predicted as
$(0.66^{+0.23}_{-0.17}) \times 10^{-7}$ and $(2.25^{+0.86}_{-0.67})
\times 10^{-7}$ with different values of the $\pi^0-\eta$ mixing angle. These results
agree with the upper limit and are consistent
with $(1.25^{+0.45}_{-0.33}) \times 10^{-7}$ from the $\pi^0-\eta-\eta^\prime-X$
scheme. However, they are less than $(1.11^{+0.39}_{-0.30}) \times 10^{-5}$
from the $\pi^0-\eta-\eta^\prime-\eta_c$ pattern by two orders
of magnitude. As byproducts, the pseudoscalar glueball mass is extracted
as $(1.61^{+0.04}_{-0.03})$~GeV, which basically agrees with $(1.75 \pm 0.16)
$~GeV of $\eta(1760)$, a possible pseudoscalar glueball candidate preferred
by dispersive analysis. All the theoretical predictions in this paper
can be tested in experiments at the Belle-II and Large Hadron
Collider-beauty detectors.

\end{abstract}


\preprint{\footnotesize  JSNU-HEP-DEC.~2026}
\maketitle


\newpage
%
%

\section{Introduction}\label{sec:Intro}

The most remarkable aspect of flavor physics is that while symmetry breaking is minimal,
it remains profoundly fascinating. The underlying reason is that the origin of broken
symmetry predicts the rich phenomena within the Standard Model and provides further
invaluable insights for the search of exotic new physics beyond the Standard Model.
In the heavy flavor sector, the $B$-meson decays offer a unique platform to explore rich
flavor dynamics. Nowadays, the involved low-energy quantum chromodynamics (QCD),
particularly the quark dynamics inside hadrons, presents an intriguing and
challenging field of research.

\begin{figure}[!!htb]
\centering
\begin{tabular}{l}
\includegraphics[width=0.30\textwidth]{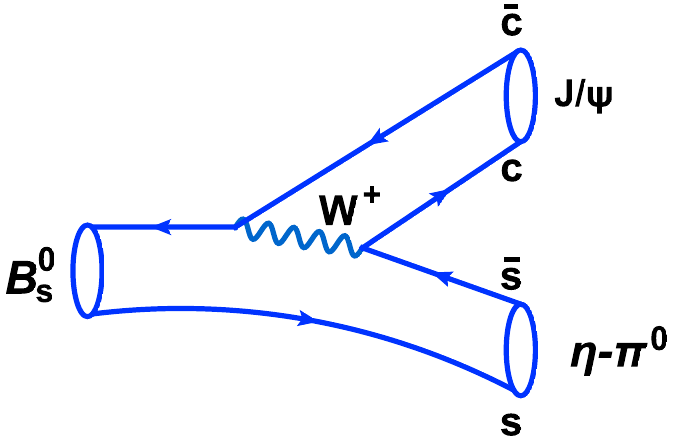}
\end{tabular}
\vspace{-0.2cm}
\caption{(Color online) Leading quark-level Feynman diagram for the decay $B_s^0 \to J/\psi \pi^0$
via the $\eta-\pi^0$ transition. }
\label{fig:fig1}
\end{figure}

Recently, the Belle Collaboration reported an upper limit on the branching ratio of
rare decay $B_s^0\rightarrow J/\psi\pi^0$ at the $90\%$ confidence level~\cite{Belle:2023tdz},
\beq
{\rm BR}(B_s^0\rightarrow J/\psi\pi^0) &<& 1.21 \times10^{-5}\;.
\label{eq:psipi0-s}
\eeq
In principle, this type of decay with the final state $\pi^0$ is extremely
suppressed by the Okubo-Zweig-Iizuka
(OZI) rule~\cite{Okubo:1963fa,Zweig:1964ruk,Iizuka:1966fk}, as
the transition $B_s^0 \to \pi^0$ cannot occur naturally at the tree level. However,
it could be achieved via the $\eta-\pi^0$ transition due to the violation of the strong
isotopic-spin symmetry~\cite{Oreglia:1980zn}.
The violation of the isospin symmetry, which leads to the mixing of
$\pi^0-\eta$, has been confirmed both theoretically and experimentally.
The decay $B_s^0 \to J/\psi \pi^0$ can then proceed via $B_s^0 \to J/\psi \eta$, 
as illustrated  in Fig.~\ref{fig:fig1}, with the $\eta$ meson transiting
to $\pi^0$ under the assumption of isospin admixture in the $\pi^0$. It is evident that
future observations of this mode will require significant contributions from isospin violation,
which have been extensively studied
in typical processes, e.g., $\psi^\prime \to J/\psi (\pi^0, \eta)$
\cite{Oreglia:1980zn,BESIII:2012uuq,Ioffe:1980mx,Guo:2010ak}.

As pointed out in the literature, see, e.g., Ref.~\cite{Voloshin:2007dx}, the violation of
isospin symmetry in QCD arises from the mass difference $m_d - m_u$ between the $u$ and $d$
quarks. If $m_u \neq m_d$, the states $\pi^0$ and $\eta$ mix with the mixing angle $\delta$
proportional to the ratio of the $SU(2)$-breaking mass difference $m_d - m_u$ to the
$SU(3)$-breaking mass difference $m_s - \overline{m}$~\cite{Gross:1979ur,Gasser:1982ap},
\beq
\tan2\delta &=& \frac{\sqrt{3}}{2} \cdot \frac{m_d -m_u}{ m_s -\overline{ m}}\;.
\label{eq:delta-qm}
\eeq
Here, $\overline{m} = \frac{1}{2} (m_d + m_u)$. Certainly, the mixing angle $\delta$ can also
be determined phenomenologically by the ratio of branching ratios (BR) of, for example, the decays
$\eta^\prime \to \pi^+\pi^-\pi^0$
and $\eta^\prime \to \pi^+\pi^-\eta$, with $\delta^2 = (5.18 \pm 0.71) \times
10^{-4}$~\cite{Li:2020ylu}. Note that the broken $SU(3)$-flavor symmetry leads to the well-known
$\eta-\eta^\prime$ mixing strongly connected with the $U(1)_A$ anomaly of QCD~\cite{Escribano:2005qq}.
Therefore, it seems that the mixing of $\pi^0-\eta-\eta^\prime$ may allow us to obtain a reliable
prediction of the $B_s^0 \to J/\psi \pi^0$ branching ratio.

The structure and mixing of the pseudoscalar mesons $\eta$ and $\eta'$ have long been an intriguing
topic in hadron physics, as well as in the heavy flavor physics, in particular, the weak decays of
heavy flavored hadrons. The phenomenon induced by the $\eta-\eta^\prime$ mixing has attracted much
attention in the community. Presently, two equivalent mixing bases, namely, the quark-flavor basis
and the singlet-octet basis, are proposed~\cite{Feldmann:1999uf,Feldmann:1998vh,Feldmann:1998sh,ParticleDataGroup:2026mpi},
\beq
\left(\begin{array}{c}
        |\eta\rangle\\
        |\eta^\prime\rangle
    \end{array}\right)
    &=&
\left(\begin{array}{cc}
        \cos\varphi    &   -\sin\varphi \\
        \sin\varphi    &    \cos\varphi
    \end{array}\right)
\left(\begin{array}{c}
        |\eta_q\rangle\\
        |\eta_s\rangle
    \end{array}\right)\;,
\label{eq:QFmixing}
\eeq
with the non-strange flavor state $|\eta_q\rangle=(|u\bar{u}\rangle+|d\bar{d}\rangle)/\sqrt{2}$,
the strange flavor state $|\eta_s\rangle=|s\bar{s}\rangle$, and the mixing angle $\varphi$
\cite{Feldmann:1998vh,Feldmann:1998sh,Feldmann:1999uf,Feldmann:2002kz}, and
\beq
\left(\begin{array}{c}
        |\eta\rangle\\
        |\eta^\prime\rangle
    \end{array}\right)
    &=&
\left(\begin{array}{cc}
        \cos\theta    &   -\sin\theta\\
        \sin\theta    &    \cos\theta
    \end{array}\right)
\left(\begin{array}{c}
        |\eta_8\rangle\\
        |\eta_1\rangle
    \end{array}\right)\;,
\label{eq:SOmixing}
\eeq
with the flavor-octet state $|\eta_8\rangle=|u\bar{u}+d\bar{d}-2s\bar{s}\rangle/\sqrt{6}$,
the flavor-singlet state $|\eta_1\rangle=|u\bar{u}+d\bar{d}+s\bar{s}\rangle/\sqrt{3}$,
and the mixing angle $\theta$~\cite{Bramon:1997va,Feldmann:1999uf}.
Here, $\theta$ and $\varphi$ satisfy the relation $\theta= \varphi -
\theta_i$ with the ideal mixing angle $\theta_i \simeq 54.7^{\circ}$.

However, as presented in {\it Reviews of Particle Physics} by Particle Data Group 2026 (PDG2026)
\cite{ParticleDataGroup:2026mpi}, the anomalously large (small) branching ratios of $B_s^0 \to
J/\psi \eta (\eta^\prime)$ cannot be satisfactorily interpreted through the standard two-state
$\eta-\eta^\prime$ mixing. The interested readers can refer to, e.g., Ref.~\cite{Liu:2012ib} for
detail and references therein. And, more importantly, the Large Hadron Collider-beauty (LHCb)
Collaboration reported the improved measurements of the decays $B^0 \to J/\psi (\eta, \eta^\prime)$
with high precision very recently~\cite{ParticleDataGroup:2026mpi,LHCb:2025sgp}. Here, $B^0$ denotes
the $B_d^0$ and $B_s^0$, respectively.
\begin{itemize}
\item[(a)]{\it Branching ratios }
\beq
{\rm BR}(B_d^0\rightarrow J/\psi\eta)&=&
\begin{cases}
(9.92 \pm 0.79 \pm 0.42 \pm 0.46) \times10^{-6} & ({\rm LHCb})
\\
(1.23 \pm 0.19) \times10^{-5} & ({\rm PDG2026})
\end{cases}\;,
\label{eq:BR-psieta-d-ex}
\\
{\rm BR}(B_d^0\rightarrow J/\psi\eta^\prime)&=&
\begin{cases}
(5.06 \pm 0.48 \pm 0.32 \pm 0.24) \times 10^{-6} & ({\rm LHCb})
\\
(5.9\pm1.2) \times 10^{-6} & ({\rm PDG2026})
\end{cases}\;,
\label{eq:BR-psietap-d-ex}
\\
{\rm BR}(B_s^0\rightarrow J/\psi\eta)&=&
\begin{cases}
(4.58 \pm 0.14 \pm 0.16 \pm 0.26) \times 10^{-4} & ({\rm LHCb})
\\
(4.45 \pm 0.25) \times 10^{-4} & ({\rm PDG2026})
\end{cases}\;,
\label{eq:BR-psieta-s-ex}
\\
{\rm BR}(B_s^0\rightarrow J/\psi\eta^\prime)&=&
\begin{cases}
(3.76 \pm 0.13 \pm 0.19 \pm 0.21) \times 10^{-4} & ({\rm LHCb})
\\
(3.53 \pm 0.22) \times 10^{-4} & ({\rm PDG2026})
\end{cases}\;,
\label{eq:BR-psietap-s-ex}
\eeq

\item[(b)]{\it Typical relative ratios}
\beq
\frac{{\rm BR}(B_d^0 \to J/\psi\eta^\prime)}{{\rm BR}(B_d^0 \to J/\psi\eta)}
&=& 0.48\pm 0.06 \pm 0.02 \pm 0.01 \;,
\label{eq:Rd-etap-eta-ex}
\\
\frac{{\rm BR}(B_s^0\to J/\psi\eta^\prime)}{{\rm BR}(B_s^0 \to J/\psi\eta)}
&=& 0.80\pm 0.02 \pm 0.02 \pm 0.01 \;,
\label{eq:Rs-etap-eta-ex}
\\
\frac{{\rm BR}(B_d^0 \to J/\psi\eta)}{{\rm BR}(B_s^0 \to J/\psi\eta)}
&=& (2.16 \pm 0.16 \pm 0.05 \pm 0.07)\times 10^{-2}\;,
\label{eq:Rds-eta-ex}
\\
\frac{{\rm BR}(B_d^0 \to J/\psi\eta^\prime)}{{\rm BR}(B_s^0 \to J/\psi\eta^\prime)}
&=& (1.33 \pm 0.12 \pm 0.05 \pm 0.04) \times 10^{-2}\;,
\label{eq:Rds-etap-ex}
\\
\frac{{\rm BR}(B_s^0 \to J/\psi\eta)}{{\rm BR}(B_s^0 \to J/\psi\phi)}
&=& (4.50 \pm 0.14 \pm 0.16 \pm 0.13) \times 10^{-1}\;,
\label{eq:Rs-etaphi-ex}
\\
\frac{{\rm BR}(B_s^0\rightarrow J/\psi\eta^\prime)}{{\rm BR}(B_s^0\rightarrow J/\psi\phi)}
&=& (3.70 \pm 0.13 \pm 0.18 \pm 0.11) \times 10^{-1}\;,
\label{eq:Rs-etapphi-ex}
\eeq
\end{itemize}
where the first uncertainties are statistical, the second are systematic, and the last uncertainties correspond
to external inputs~\cite{LHCb:2025sgp}, respectively. Note that, for the world-averaged data given by
PDG2026~\cite{ParticleDataGroup:2026mpi}, all uncertainties have been added in quadrature. Evidently, the
latest measurements require that the anomaly in the decays $B_s^0 \to J/\psi (\eta, \eta^\prime)$ should be
explored going definitely beyond the two-state $\eta-\eta^\prime$ mixing. However, in fact, it cannot yet work
as expected through the mixing of three states $\pi^0-\eta-\eta^\prime$ due to nontrivial constraints
of the data of $B^0 \to J/\psi (\eta, \eta^\prime)$ shown above.

A naive explanation is in order. Employing the flavor states $|\pi_q^0\rangle = (|u\bar{u}\rangle - |d\bar{d}
\rangle)/\sqrt{2}$, $|\eta_q \rangle$, and $|\eta_s\rangle$,
and the mixing matrix $U(\delta, \varphi)$~\cite{Li:2020ylu},
the three-state $\pi^0-\eta-\eta^\prime$ mixing is constructed as,
\beq
\left( \begin{array}{c}
        |\pi^0\rangle\\
        |\eta\rangle\\
        |\eta^\prime\rangle
    \end{array}   \right)
&=&
\left( \begin{array}{ccc}
            \cos\delta   &-\sin\delta\cos\varphi   &\sin\delta\sin\varphi\\
            \sin\delta   &\cos\delta\cos\varphi    &-\cos\delta\sin\varphi\\
                 0       &    \sin\varphi          &      \cos\varphi
        \end{array}  \right)
\left( \begin{array}{c}
        |\pi_q^0\rangle\\
        |\eta_q\rangle\\
        |\eta_s\rangle
    \end{array} \right).
\label{eq:tri-mixing}
\eeq
According to the discussions in~\cite{Chao:1989yp,Miller:1990iz}, the $\pi^0-\eta^\prime$ mixing angle is
so small ($ \sim 5 \times 10^{-3}$) that it has been safely neglected in Eq.~(\ref{eq:tri-mixing}).
Hence, the relative ratio between the branching ratios of $B_s^0 \to J/\psi \eta^\prime$ and
$B_s^0 \to J/\psi
\eta$ will change from $\cot^2\varphi$ in the two-state $\eta-\eta^\prime$ mixing
to $\cot^2\varphi/\cos^2\delta$ in the three-state $\pi^0-\eta-\eta^\prime$ one.
Taking the mixing angles $\delta \sim (1 - 2)\%$~\cite{Gross:1979ur,
Gasser:1982ap,Chao:1989yp,Miller:1990iz,Li:2020ylu} and $\varphi < 45^\circ$~\cite{Charng:2006zj,LHCb:2025sgp},
we clearly observe that the ratio remains significantly larger than $1$
in both two-state $\eta-\eta^\prime$ and three-state $\pi^0-\eta-\eta^\prime$ mixing patterns,
which is contrary to current data. Nevertheless,
the state $\pi^0$ receives a strange component from the strange flavor state $\eta_s$ with few percent.
It is noteworthy that the branching ratios of $B^0 \to J/\psi (\eta, \eta^\prime)$ are of
great importance because of their relation to the $\eta-\eta^\prime$ mixing parameters
and to a possible contribution of gluonic components in them~\cite{Cheng:2008ss,Datta:2001ir,DiDonato:2011kr,Fleischer:2011ib,LHCb:2014oms}.
Since the first measurements of the branching ratios and the relative ratio $R_{s}$
for $B_s^0 \to J/\psi (\eta, \eta^\prime)$ at the Belle detector in
2012~\cite{Belle:2012aa}, some of us
have employed the three-state $\eta-\eta^\prime-G$ mixing ($G$ is
the physical pseudoscalar glueball) to preliminarily clarify this anomaly
by fitting to the $B^0 \to J/\psi (\eta, \eta^\prime)$ data, which
includes a significant pseudoscalar glueball component in the $\eta^\prime$ state~\cite{Liu:2012ib}.

Speaking of the pseudoscalar glueball, a brief essential introduction to its current status
is provided. One of the important predictions of QCD at low energy
is the existence of glueballs. The identification of the pseudoscalar
glueball remains a long-standing unresolved problem to this day. The possible candidates such as
$\eta(1405)$~\cite{Cheng:2008ss,Li:2007ky,He:2009sb,Tsai:2011dp}, $X(1835)$~\cite{Kochelev:2005vd}, and $\eta(1760)$
\cite{Page:1996ss,Wu:2000yt,Li:2021gsx} have been extensively analyzed with different models in the past decades.
It seems that the $0^{-+}$ glueball with mass below $1.5$~GeV should be ruled out~\cite{Qin:2017qes}. However, the quenched lattice QCD calculations predicted the lightest pseudoscalar glueball mass to be around
$2.4-2.6$~GeV~\cite{Athenodorou:2020ani,Morningstar:1999rf,Chen:2005mg}. Very recently, the BESIII Collaboration reported a $0^{-+}$ glueball-predominated state, namely, $X(2370)$~\cite{BESIII:2026mvn}.
This is particularly exciting. Of course, it must withstand further cross-verification
from both experimental and theoretical perspectives.
At least several distinct theoretical interpretations of the $X(2370)$ have been available
since the related report~\cite{BESIII:2026mvn} was released.
Typically, for example, the $X(2370)$ can be naturally interpreted as a
$\bar{\Sigma}\Sigma$ molecule-dominated state~\cite{Ben:2026afy}, interpreting $X(2370)$ as a glueball-dominated state should be treated with caution~\cite{Peng:2026yol}, etc..
Moreover, based on dispersive analysis, this
resonance is suggested as the first-excited pseudoscalar glueball~\cite{Li:2024fko}.
All in all, the search for pseudoscalar glueball remains challenging yet appealing.

\begin{figure}[!htb]
\centering
\begin{tabular}{l}
\includegraphics[width=0.70\textwidth]{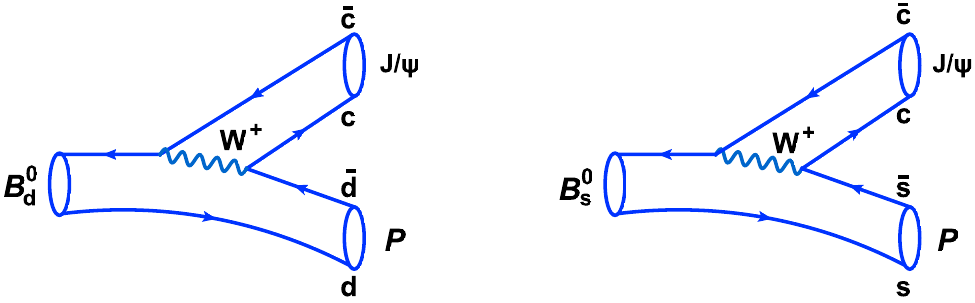}
\end{tabular}
\vspace{-0.1cm}
\caption{(Color online) Leading quark-level Feynman diagrams for the decay
$B^0 \to J/\psi P$ with $P= \pi^0, \eta, \eta^\prime$. }
\label{fig:fig2}
\end{figure}

Motivated by the currently precise measurements on the decays of
$B^0 \to J/\psi (\eta, \eta^\prime)$~\cite{LHCb:2025sgp}, together
with the recently updated branching ratio of $B_d^0 \to J/\psi \pi^0$ at the
Belle-II~\cite{Belle-II:2024hqw}
and LHCb~\cite{LHCb:2024ier} detectors,
\beq
{\rm BR}(B_d^0\rightarrow J/\psi\pi^0)&=&
\begin{cases}
(1.670 \pm 0.077 \pm 0.069 \pm 0.095) \times 10^{-5} & ({\rm LHCb})
\\
(2.00 \pm 0.12 \pm 0.09) \times 10^{-5} & ({\rm Belle-II})
\\
(1.73 \pm 0.09) \times 10^{-5} & ({\rm PDG2026})
\end{cases}\;,
\label{eq:BR-psipi0-d}
\eeq
and the new relative ratio deduced from the latest ${\rm BR}(B_d^0 \to J/\psi \eta)= (9.92 \pm 1.01)
\times 10^{-6}$~\cite{LHCb:2025sgp} and the previously world-averaged
${\rm BR}(B_d^0 \to J/\psi \pi^0) =
(1.66 \pm 0.10) \times 10^{-5}$~\cite{ParticleDataGroup:2024cfk}
as
\beq
R_0^{\rm exp} &\equiv&
\frac{\Phi^3(B_d^0 \to J/\psi \pi^0)}{\Phi^3(B_d^0 \to J/\psi \eta)} \cdot
\frac{{\rm BR}(B_d^0 \to J/\psi \eta)}{{\rm BR}(B_d^0 \to J/\psi \pi^0)}
= 0.66 \pm 0.08\;,
\label{eq:R0-pieta-d}
\eeq
we shall therefore conduct a thorough study of $B^0 \to J/\psi P$, where $P= \pi^0, \eta,
\eta^\prime$, by formulating the four-state $\pi^0-\eta-\eta^\prime-G$ mixing within
the improved perturbative QCD (iPQCD) formalism~\cite{Liu:2018kuo,Liu:2020upy,Liu:2023kxr}.
This will enable us to predict the branching ratio of $B_s^0 \to J/\psi \pi^0$
in a convincing manner. The leading quark-level Feynman
diagrams for the decay $B^0 \to J/\psi P$ can be seen in Fig.~\ref{fig:fig2}.
It is well known that the perturbative
QCD (PQCD) factorization approach~\cite{Keum:2000ph,Keum:2000wi,Lu:2000em,Lu:2000hj} has
been widely utilized to compute hadronic matrix elements in the exclusive decays of
heavy $b$-quark mesons and baryons~\cite{Ali:2007ff,Xiao:2013lia,Zou:2015iwa,Chai:2022ptk,Wang:2026ujp}. Building upon the PQCD factorization framework,
the iPQCD formalism incorporates a new Sudakov factor that includes charm quark mass
effects and provides an effective and more self-consistent framework for heavy-flavored
$b$-hadron decays into charmonia~\cite{Liu:2018kuo,Liu:2020upy}. Therefore,
the theoretical results for the observables will be made to globally comply with the
nontrivial constraints from the latest data of $B^0 \to J/\psi P$
to the greatest extent possible.
Near-future measurements at the Belle-II and LHCb detectors could provide
more stringent constraints and tests for the theoretical predictions made in
this work. This would aid in further understanding the QCD dynamics of
the related channels, as well as the involved hadrons.

The paper is organized as follows.
In Sec.~\ref{sec:form},
the four-state $\pi^0-\eta-\eta'-G$ mixing is formulated and the perturbative
calculations of $B^0 \to J/\psi P$ are analyzed.
In Sec.~\ref{sec:randd}, the numerical results and the phenomenological analyses
on the branching ratios and typical relative ratios are given explicitly.
Finally, a short summary is provided in Sec.~\ref{sec:summary}.


\section{ Formalism and perturbative calculations}
\label{sec:form}

In this section, we will formulate the mixing system of four states
$\pi^0-\eta-\eta^\prime-G$ and give the related parameters. Then we
perform the perturbative analysis of $B^0 \to J/\psi P$ and
present the decay amplitudes.

\subsection{\boldmath Four-state $\pi^0-\eta-\eta^\prime-G$ mixing}
In this subsection, we focus on formulating
the mixing system of four-states $\pi^0-\eta-\eta^\prime-G$
and neglect other possible admixtures
from $c\bar c$ states and radial excitations~\cite{Chao:1989yp,Miller:1990iz}.
Note that the mixing between $\pi^0_q$ and $g$ is negligibly small, as it is
isospin-violating and involves a large mass gap~\cite{Li:2020ylu}. Meanwhile,
the $\pi^0_q-\eta_1$ mixing is suppressed~\cite{Gardner:2005pq,Bardeen:2003kt}.
These two possible mixing terms are therefore neglected.
In the $SU(3)$ limit, the $\eta_8-g$ mixing vanishes by symmetry and
is also dropped~\cite{Qin:2017qes}. Due to approximations in the
mixing angles, the resulting mixing matrix is dependent on the order of rotations performed.
Both the octet and singlet states, $\eta_8$ and $\eta_1$, contain gluonic content.
It is therefore natural to first
mix $\eta_8$, $\eta_1$, and $g$, and then mix $\pi^0_q$, $\eta_8$, and $\eta_1$
to form the physical $\pi^0$, $\eta$, and $\eta'$~\cite{Tsai:2011dp}.
Hence, the physical states $|\pi^0\rangle$, $|\eta\rangle$, $|\eta'\rangle$,
and $|G\rangle$ are related to the flavor state $|\pi_q^0\rangle$,
octet state $|\eta_8\rangle$, singlet state $|\eta_1\rangle$, and unmixed glueball state
$|g\rangle$, via the following rotations,
\beq
    \left(
    \begin{array}{c}
        |\pi^0\rangle\\|\eta\rangle\\|\eta'\rangle\\|G\rangle
    \end{array}
\right) &=& V_{12}(\delta)V_{23}(\theta)V_{34}(\varphi_G)
\left(
    \begin{array}{c}
        |\pi_q^0\rangle\\|\eta_8\rangle\\|\eta_1\rangle\\|g\rangle
    \end{array}
\right).
\label{eq:tetra-mixing}
\eeq
in which, the submixing matrices $V_{12}(\delta)$, $V_{23}(\theta)$,
and $V_{34}(\varphi_G)$ are explicitly provided as
\beq
V_{12}(\delta) &=&
\left(
        \begin{array}{cccc}
            \cos\delta&-\sin\delta&0&0\\
            \sin\delta&\cos\delta&0&0\\
            0&0&1&0\\
            0&0&0&1
        \end{array}
\right)
\eeq
for $\pi^0_q-\eta_8$ mixing,
\beq
V_{23}(\theta)&=&
\left(
        \begin{array}{cccc}
            1&0&0&0\\
            0&\cos\theta&-\sin\theta&0\\
            0&\sin\theta&\cos\theta&0\\
            0&0&0&1
        \end{array}
\right)
\eeq
for $\eta_8-\eta_1$ mixing, and
\beq
V_{34}(\varphi_G) &=&
\left(
        \begin{array}{cccc}
            1&0&0&0\\
            0&1&0&0\\
            0&0&\cos\varphi_G&\sin\varphi_G\\
            0&0&-\sin\varphi_G&\cos\varphi_G\\
        \end{array}
\right)
\eeq
for $\eta_1-g$ mixing.
Additionally, the octet and singlet states are related to the flavor states via
\beq
\left(
    \begin{array}{c}
        |\pi^0_q\rangle\\|\eta_8\rangle\\|\eta_1\rangle\\|g\rangle
    \end{array}
\right)=V_{23}(\theta_i)
\left(
    \begin{array}{c}
        |\pi_q^0\rangle\\|\eta_q\rangle\\|\eta_s\rangle\\|g\rangle
    \end{array}
\right)\;.
\label{eq:transform}
\eeq

The flavor states can then be converted into the physical states
through the mixing matrix
\beq
    \left(
    \begin{array}{c}
        |\pi^0\rangle\\|\eta\rangle\\|\eta'\rangle\\|G\rangle
    \end{array}
\right) &=& U(\delta,\varphi,\varphi_G)
\left(
    \begin{array}{c}
        |\pi_q^0\rangle\\|\eta_q\rangle\\|\eta_s\rangle\\|g\rangle
    \end{array}
\right)\;,
\eeq
with
\beq
U(\delta,\varphi,\varphi_G)&=&
V_{12}(\delta)V_{23}(\theta)V_{34}(\varphi_G)V_{23}(\theta_i)
 \non
&=&
\left(\begin{array}{cccc}
 c\delta & -s\delta(c\varphi+s\theta s\theta_i\Delta_G) & -s\delta(-s\varphi+s\theta c\theta_i\Delta_G) & s\delta s\theta s\varphi_G\\
 s\delta & c\delta(c\varphi+s\theta s\theta_i\Delta_G) & c\delta(-s\varphi+s\theta c\theta_i\Delta_G) & -c\delta s\theta s\varphi_G\\
       0 & s\varphi-c\theta s\theta_i\Delta_G & c\varphi-c\theta c\theta_i \Delta_G & c\theta s\varphi_G\\
       0 & -s\theta_i s\varphi_G & -c\theta_i s\varphi_G &c\varphi_G
       \end{array}
    \right)\;,
 \label{eq:U-matrix}
\eeq
where $c$ and $s$ stand for $``\cos"$ and $``\sin"$ correspondingly, and $\Delta_G\equiv 1-\cos\varphi_G$.
It is observed that Eq.~(\ref{eq:U-matrix}) reproduces the mixing matrix in~\cite{Cheng:2008ss,Liu:2012ib}
when $\delta \to 0$, matches that in~\cite{Li:2020ylu} when $\varphi_G \to 0$,
and recovers that in~\cite{Feldmann:1998vh,Feldmann:1998sh} in the limit
where both $\delta \to 0$ and $\varphi_G \to 0$.

The pseudoscalar meson decay constants are defined by axial-vector anomaly~\cite{Qin:2017qes}.
As stated in~\cite{Feldmann:1998vh,Feldmann:1998sh}, the axial-vector currents are
\beq
J^s_{5\mu} &=& \bar{s}\gamma_{\mu}\gamma_5 s \;,
\qquad
J^{\mp}_{5\mu} = [\bar{u}\gamma_{\mu}\gamma_5u\mp\bar{d}\gamma_{\mu}\gamma_5d]/\sqrt{2}\;,
\eeq
and the axial-vector anomaly is
\beq
\partial_{\mu}J^a_{5\mu} &=& 2 i m_a \tilde{a} \gamma_5 a + \omega \;,
\eeq
where the flavor index $a=-,+,s$, and the topological charge density is given by
$\omega = \frac{\alpha_s}{4\pi} G_{\mu\nu} \tilde{G}_{\mu\nu}$,
with $G_{\mu\nu}$ denoting the gluon field strength tensor and $\tilde{G}_{\mu\nu}$ its dual.
Therefore, the decay constants are
\beq
    \langle0|\partial^{\mu}J^a_{5\mu}|P\rangle &=& M^2_Pf^a_P\;,
    \label{eq:AVC}
\eeq
Here, $M_P^2$ is the diagonal mass matrix of the physical states,
\beq
M^2_P &=&
    \left(\begin{array}{cccc}
        m^2_{\pi^0}& & & \\
         &m^2_{\eta}& & \\
         & &m^2_{\eta'}& \\
         & & &m^2_G
    \end{array}\right)\;,
    \label{eq:Mp2}
\eeq
with $m_{\pi^0}, m_{\eta}, m_{\eta^\prime}$ and $m_G$ being the
masses of pseudoscalar mesons $\pi^0$, $\eta$, $\eta'$ and pseudoscalar glueball, respectively.

Based on the above definitions and assumptions, two ways can express the mass matrix.
On the one hand, following the procedures in~\cite{Hsu:2007qc}
and neglecting the OZI-violating contributions,
the mass matrix on the flavor basis is related to the physical particle mass
via the unitary transformation, and can be written as
\beq
M_{\pi qsg} &=& U^{\dagger}M^2_P U
\;,
\label{eq:UT}
\eeq
On the other hand, the mass matrix is related to the axial vector
current divergences in a more dynamical and explicit way. In order to obtain the mass matrix in terms of
the divergences of the axial vector current, we first define the following abbreviations for
the pseudoscalar densities and the $U(1)$ anomaly matrix elements,
\beq
m^2_{\pi\pi,\pi q,\pi s,\pi g}&\equiv& \sqrt{2}\langle0|im_u\bar{u}\gamma_5u-im_d\bar{d}\gamma_5d|\pi^0_q,\eta_q,\eta_s,g\rangle/{f_{\pi}}\;,
\\
m^2_{q\pi,qq,qs,qg}&\equiv& \sqrt{2}\langle0|im_u\bar{u}\gamma_5u+im_d\bar{d}\gamma_5d|\pi^0_q,\eta_q,\eta_s,g\rangle/f_q\;,
\\
m^2_{s\pi,sq,ss,sg}&\equiv&
2\langle0|im_s\bar{s}\gamma_5s|\pi^0_q,\eta_q,\eta_s,g\rangle/f_s\;,
\\
G_{\pi,q,s,g}&\equiv& \langle0|\omega|\pi^0_q,\eta_q,\eta_s,g\rangle\;.
\eeq
According to the Eq.~(\ref{eq:UT}),
\beq
M_{\pi qsg}^{11} &=& \langle0|\partial_{\mu}J_{5\mu}^-|\pi^0_q\rangle/f_{\pi}
=\frac{\sqrt{2}}{f_{\pi}}\langle0|im_u\bar{u}\gamma_5u-im_d\bar{d}\gamma_5d|\pi^0_q\rangle
=m^2_{\pi\pi}\;,
\label{eq:M11}
\\
M_{\pi qsg}^{22} &=& \langle0|\partial_{\mu}J_{5\mu}^+|\eta_q\rangle/f_q
=\frac{\sqrt{2}}{f_q}\biggl\{\langle0|im_u\bar{u}\gamma_5u+im_d\bar{d}\gamma_5d|\eta_q\rangle
+ \langle0|\omega|\eta_q\rangle\biggr\}
\non &&
=m_{qq}^2+\sqrt{2}G_q/{f_q}\;,
\label{eq:M22}
\eeq
\beq
M_{\pi qsg}^{33} &=& \langle0|\partial_{\mu}J_{5\mu}^s|\eta_s\rangle/f_s
=\langle0|im_s\bar{s}\gamma_5s|\eta_s\rangle/f_s+\langle0|\omega|\eta_s\rangle/f_s
\non &&
=m_{ss}^2+G_s/{f_s}\;,
\label{eq:M33}
\eeq
The remaining elements follow in the same way.
Then, the mass matrix can be written as
\beq
M_{\pi qsg} &=& \left(\begin{array}{ccc}
        m^2_{\pi\pi}&m^2_{q\pi}+\sqrt{2}G_{\pi}/{f_q}&m^2_{s\pi}+G_{\pi}/{f_s}\\
        m^2_{\pi q}&m^2_{qq}+\sqrt{2}G_{q}/{f_q}&m^2_{sq}+G_{q}/{f_s}\\
        m^2_{\pi s}&m^2_{qs}+\sqrt{2}G_{s}/{f_q}&m^2_{ss}+G_{s}/{f_s}\\
        m^2_{\pi g}&m^2_{qg}+\sqrt{2}G_{g}/{f_q}&m^2_{sg}+G_{g}/{f_s}\\
    \end{array}\right)\;.
\label{eq:mass-M}
\eeq

We aim to determine the chiral masses of the light mesons meanwhile extract
the mass of pseudoscalar glueball.
Combining Eqs.~(\ref{eq:UT}) and~(\ref{eq:mass-M}),
the relations are read as,
\beq
m^2_{\pi\pi} &=& m^2_{\pi^0}U_{11}^2+m^2_{\eta}U_{21}^2+m^2_{\eta'}U_{31}^2+m^2_GU_{41}^2\;,
\label{eq:M11}
    \\
m^2_{qq}+\sqrt{2}G_{q}/{f_q} &=& m^2_{\pi^0}U_{12}^2+m^2_{\eta}U_{22}^2+m^2_{\eta'}U_{32}^2+m^2_GU_{42}^2\;,
\label{eq:M22}
    \\
m^2_{ss}+G_{s}/{f_s} &=& m^2_{\pi^0}U_{13}^2+m^2_{\eta}U_{23}^2+m^2_{\eta'}U_{33}^2+m^2_GU_{43}^2\;,
\label{eq:M33}
    \\
m^2_{sq}+G_{q}/{f_s} &=& m^2_{qs}+\sqrt{2}G_{s}/{f_q}\non &&
  = m^2_{\pi^0}U_{13}U_{12}+m^2_{\eta}U_{23}U_{22}+m^2_{\eta'}U_{33}U_{32}+m^2_GU_{43}U_{42}\;,
\label{eq:M23M32}
    \\
m^2_{qg}+\sqrt{2}G_{g}/{f_q} &=&    m^2_{\pi^0}U_{12}U_{14}+m^2_{\eta}U_{22}U_{24}+m^2_{\eta'}U_{32}U_{34}+m^2_GU_{42}U_{44}\;,
\label{eq:M42}
    \\
m^2_{sg}+G_{g}/{f_s} &=& m^2_{\pi^0}U_{13}U_{14}+m^2_{\eta}U_{23}U_{24}+m^2_{\eta'}U_{33}U_{34}+m^2_GU_{43}U_{44}\;.
\label{eq:M43}
\eeq

As discussed in~\cite{Cheng:2008ss}, the OZI-violating light-flavor pseudoscalar densities $m_{qs}$ 
and $m_{sq}$ scale as
$O(1/N_c)$ in the limit of the large color number $N_c$. Thus, we can drop them in the following analysis.
According to Eqs.~(\ref{eq:M11}),~(\ref{eq:M22}),~(\ref{eq:M33}) and~(\ref{eq:M23M32}), the unknown parameters
can be expressed as,
\beq
m_{\pi\pi}^2 &=& m^2_{\pi^0}\cos^2\delta+ m_{\eta}^2 \sin^2\delta\;,
\label{eq:mpp2}
    \\
m^2_{qq} &=& (m^2_{\pi^0}s^2\delta+m^2_{\eta}c^2\delta)(c\varphi+s\theta s\theta_i \Delta_G)^2+m^2_{\eta'}(s\varphi-c\theta s\theta_i \Delta_G)^2
    \non &&
    -\sqrt{2}(m^2_{\pi^0}s^2\delta+m^2_{\eta}c^2\delta)(c\varphi+s\theta s\theta_i \Delta_G)(-s\varphi+s\theta c\theta_i \Delta_G)f_s/{f_q}
    \non &&
    -\sqrt{2}m^2_{\eta'}(s\varphi-c\theta s\theta_i \Delta_G)(c\varphi-c\theta c\theta_i \Delta_G)f_s/{f_q}
    \non &&
    +(s^2\theta_i s^2\varphi_G-\sqrt{2}s\theta_ic\theta_is^2\varphi_Gf_s/{f_q})m_G^2\;,
\label{eq:mqq2}
   \\
m^2_{ss} &=& (m^2_{\pi^0}s^2\delta+m^2_{\eta}c^2\delta)(-s\varphi+s\theta c\theta_i \Delta_G)^2+m^2_{\eta'}(c\varphi-c\theta c\theta_i \Delta_G)^2 \non &
    &-(m^2_{\pi^0}s^2\delta+m^2_{\eta}c^2\delta)(c\varphi+s\theta s\theta_i \Delta_G)(-s\varphi+s\theta c\theta_i \Delta_G)f_q/(\sqrt{2}f_s)\non &
    &-m^2_{\eta'}(s\varphi-c\theta s\theta_i \Delta_G)(c\varphi-c\theta c\theta_i \Delta_G)f_q/(\sqrt{2}f_s)\non &
    &+[c^2\theta_i s^2\varphi_G-s\theta_ic\theta_is^2\varphi_Gf_q/(\sqrt{2}f_s)]m_G^2\;,
\label{eq:mss2}
\eeq
Note that, in Eq.~(\ref{eq:M42}), it is safe to neglect $m_{qg}^2$ and keep only $\sqrt{2}G_{g}/f_q$
since $m_{qg}^2\ll m_{qq}^2$ with $m_{qq}^2$ about 36 times smaller than $\sqrt{2}G_{g}/f_q$.
However, it is not obvious that we can neglect $m_{sg}^2$ in Eq.~(\ref{eq:M43}),
since so far we know only the relation
$m_{sg}\ll m_{ss}$, but have no more information about the values of $m_{sg}$~\cite{Qin:2017qes}.
To proceed, we retain the $m_{sg}$ term.
Quenched lattice QCD gives $G_g \in [-0.046, -0.062]\ {\rm GeV}^3$~\cite{Chen:2005mg}.
According to Eq.~(\ref{eq:M42}),
\beq
m_G &=& \Biggl\{(s\theta_i s\varphi_G c\varphi_G\big)^{-1}\cdot
\Big[-\sqrt{2}G_g/{f_q}
    -m_{\pi^0}^2s^2\delta s\theta s\varphi_G(c\varphi+s\theta s\theta_i \Delta_G)
    \non &&
    -m_{\eta}^2c^2\delta s\theta s\varphi_G(c\varphi+s\theta s\theta_i \Delta_G)
    +m_{\eta'}^2(s\varphi-c\theta s\theta_i \Delta_G)c\theta s\varphi_G\Big]\Biggr\}^{1/2}\;.
\label{eq:mG}
\eeq

\subsection{ Perturbative QCD analysis}

The processes of $B$-meson decays into charmonia plus a light meson have been
extensively investigated within the PQCD framework, such as those in~\cite{Chen:2005ht,Liu:2009yno,Liu:2013nea,Liu:2014doa,Liu:2019ymi,
Xiao:2019mpm,Yao:2022zom,Ren:2023ebq,Chang:2025kfa,Li:2025ddc}. Thus, the
factorization formulas of $B^0 \to J/\psi P$ can be easily obtained with the
proper replacements from the literature, e.g.,~\cite{Liu:2009yno}.
Specifically, for $B_s^0 \to J/\psi P$ modes, the factorization formulas
can be obtained through the replacements of the distribution amplitude
$\phi_{B_d^0}(x, \boldsymbol{b})
\to \phi_{B_s^0}(x,\boldsymbol{b})$ and the distribution amplitude $\phi_K(x) \to \phi_P(x)$
with chiral mass $m_0^K \to m_0^P$ and Gegenbauer moment $a_2^K \to a_2^P$ from that
of the golden channel $B_d^0 \to J/\psi K_S^0$ in~\cite{Liu:2009yno}.
While, for $B_d^0 \to J/\psi P$ modes, the necessary replacements are
the Cabibbo-Kobayashi-Maskawa (CKM)
matrix elements $V_{cs} \to V_{cd}$ and $V_{ts} \to V_{td}$, besides of the above-mentioned ones.
The updated and new ingredients are as follows,
\begin{itemize}
\item[]{(1)}
The new Sudakov factor $S_c(x, P)$ for $J/\psi$ with strong coupling $\alpha_s$ at next-to-leading order
will be adopted. The explicit expression can be found in~\cite{Liu:2023kxr}.

\item[]{(2)}
With the mass scales given in Eqs.~(\ref{eq:mpp2}),~(\ref{eq:mqq2}), and~(\ref{eq:mss2}),
the chiral masses of the flavor states $\pi_q^0$, $\eta_q$, and $\eta_s$ are newly derived
with the relations $m_0^{\pi_q^0} \equiv m^2_{\pi\pi}/(2m_q)$,
$m_0^{\eta_q} \equiv m^2_{qq}/(2m_q)$, and
$m_0^{\eta_s} \equiv m^2_{ss}/(2m_s)$~\cite{Charng:2006zj}.
And the Gegenbauer moment in the leading-twist distribution amplitude of the considered
pseudoscalar meson $P$ is chosen as $a_2^P = 0.25 \pm 0.15$~\cite{Ball:2004ye,Ball:2006wn}.

\item[]{(3)}
The latest CKM matrix elements and the lifetime of $B^0$ meson presented in PDG2026 are utilized.
\end{itemize}

Note that, in principle, the decay amplitude of $B^0 \to J/\psi P$ can receive new contributions
from the admixtures of four-states of $\pi^0-\eta-\eta^\prime-G$.
Specifically, due to the mixing of $\pi^0-\eta$, $B_d^0 \to J/\psi \eta_q$ can contribute to
$B_d^0 \to J/\psi \pi^0$, and $B_d^0 \to J/\psi \pi_q^0$ will contribute to
$B_d^0 \to J/\psi \eta$, respectively. However, because of the extremely small isospin breaking effects,
i.e., $\sin \delta \simeq \delta \sim (1-2)\%$, these new contributions are too
small to change the decay rates of $B_d^0 \to J/\psi \pi^0$ and $B_d^0 \to J/\psi \eta$ indeed.
Meanwhile, thanks to the highly suppressed contributions from $B^0 \to J/\psi G$~\cite{Lu:2013jj},
the $B^0 \to J/\psi \eta^\prime$ branching ratios are solely from the $B_d^0 \to J/\psi \eta_q$
and $B_s^0 \to J/\psi \eta_s$, respectively.
According to the aforementioned mixing pattern given in Eq.~(\ref{eq:U-matrix}),
the $B^0\rightarrow J/\psi P$ decay amplitudes with the physical states
could therefore be read explicitly
as follows
\beq
\sqrt{2}{\cal A}(B_d^0 \to J/\psi\pi^0)&=& A(B_d^0 \to J/\psi\pi^0_q) \cdot (-\cos\delta)\;,
\label{eq:DA-bd2pi}
\\
{\cal A}(B_s^0 \to  J/\psi\pi^0)&=& A(B_s^0 \to J/\psi\eta_s)\cdot [-\sin\delta(-\sin\varphi+\sin\theta\cos\theta_i\Delta_G)]\;,
\label{eq:DA-bs2pi}
\\
\sqrt{2}{\cal A}(B_d^0 \to J/\psi\eta)&=& A(B_d^0 \to J/\psi\eta_q)\cdot [\cos\delta(\cos\varphi+\sin\theta\sin\theta_i\Delta_G)]\;,
\label{eq:DA-bd2eta}
\\
\sqrt{2}{\cal A}(B_d^0 \to J/\psi\eta^\prime)&=& A(B_d^0 \to J/\psi\eta_q)\cdot (\sin\varphi-\cos\theta\sin\theta_i\Delta_G)\;,
\label{eq:DA-bd2etap}
\\
{\cal A}(B_s^0 \to J/\psi\eta)&=& A(B_s^0\rightarrow J/\psi\eta_s)\cdot [\cos\delta(-\sin\varphi+\sin\theta\cos\theta_i\Delta_G)]\;,
\label{eq:DA-bs2eta}
\\
{\cal A}(B_s^0\rightarrow J/\psi\eta^\prime)&=& A(B_s^0\rightarrow J/\psi\eta_s)\cdot (\cos\varphi-\cos\theta\cos\theta_i \Delta_G)\;,
\label{eq:DA-bs2etap}
\eeq
where $A(B^0 \to J/\psi (\pi^0_q, \eta_q, \eta_s))$ is the decay amplitude
with the flavor states. It is emphasized that various contributions at the
known next-to-leading order accuracy have been included, which can be
referred to~\cite{Liu:2009yno} for more detail.

The branching ratio of the decay $B^0\rightarrow J/\psi P$ could then be written as
\beq
{\rm BR}(B^0\rightarrow J/\psi P)
&\equiv&
\tau_{B^0}\cdot\Gamma(B^0\rightarrow J/\psi P) \non
&=&
\tau_{B^0}\cdot\frac{G_F^2}{32\pi m_{B^0}}\cdot
\Phi(r_{J/\psi}, r_P)\cdot|{\cal A}(B^0 \rightarrow J/\psi P)|^2\;,
\eeq
where $\tau_{B^0}$ is the lifetime of $B^0$ meson and $\Phi(r_{J/\psi} ,r_P)$
stands for the phase space factor of $B^0\rightarrow J/\psi P$
with $\Phi(x,y)\equiv\sqrt{[1-(x-y)^2][1-(x+y)^2]}$.

\section{Numerical Results and Discussions}
\label{sec:randd}

In this section, we will present our numerical results and make the phenomenological discussions.
The essential comments regarding the input parameters are given first as follows:
\begin{itemize}
\item

The masses of various particles, the decay constants of initial and
final states (in units of GeV), and the $B^0$ meson lifetimes (in unit of ps)
are collected below~\cite{ParticleDataGroup:2026mpi,Keum:2000ph,Keum:2000wi,Lu:2000em}:
\beq
m_W &=& 80.41\;, \quad m_{B_d^0} = 5.28\;, \quad m_{B_s^0} = 5.37\;,
\quad m_{J/\psi} = 3.097\;, \quad m_b = 4.8\;, \quad m_c = 1.5\;, \non
m_{\pi^0} &=& 0.135\;, \quad m_{\eta} = 0.548\;,  \quad
m_{\eta'} = 0.958\;, \quad m_u =0.0029\;, \quad
m_d = 0.0063\;, \quad m_s = 0.1254\;,
\\
f_{\pi} &=& 0.131\;, \quad f_{J/\psi}=0.405\;, \quad f_{B_d^0} = 0.21 \;,
\quad f_{B_s^0} = 0.23 \;, \quad \tau_{B_d^0} = 1.512\;, \quad
\tau_{B_s^0} = 1.515\;.\nonumber
\label{eq:mass}
\eeq

\item

The following set of parameters in the $\pi^0-\eta-\eta^\prime-G$ mixing system
is adopted to achieve global consistency between theory and experiment for various
observables of $B^0 \to J/\psi P$
~\cite{Gross:1979ur,Escribano:2020jdy,Kou:1999tt,Chen:2005mg,Feldmann:1998vh,Feldmann:1998sh,Escribano:2007cd,Feldmann:1999uf}.
\beq
\delta &=& 0.0123~\text{rad}\;, \qquad
\theta = -11.4^{\circ}\;, \qquad
\varphi = 43.3^{\circ}\;, \qquad
\varphi_G = 29.6^\circ\;,
\non
G_g &=& -0.062~\text{GeV}^3\;, \qquad
f_q =1.07\ f_\pi\;, \qquad
f_s =1.32\ f_\pi\;.
\label{eq:pref-inputs}
\eeq
Several essential comments are in order. (1) The $\pi^0-\eta$ mixing angle $\delta$
is determined by Eq.~(\ref{eq:delta-qm})
with the masses of light current-quark given in PDG2026~\cite{ParticleDataGroup:2026mpi}.
(2) No consensus has yet emerged on a well-constrained range for the gluonic mixing angle $\varphi_G$~\cite{Cheng:2008ss}.
Only various different values of $\varphi_G$ are given in the literature, such as
$(12\ \pm\ 13)^{\circ}$
obtained by analyzing the data of radiative decays $P\rightarrow\gamma V$
and $V\rightarrow\gamma P$~\cite{Escribano:2007cd},
$(32^{+11}_{-22})^{\circ}$ extracted from glueball-rich process $J/\psi\rightarrow VP$~\cite{Escribano:2009jti},
$(28.1^{+3.9}_{-4.0})^{\circ}$ determined by the LHCb Collaboration
under the approximation of zero $\eta$-glueball mixing~\cite{LHCb:2025sgp}, and so forth.
The value $\varphi_G= (29.6 \pm 3)^\circ$ in this work agrees well with $\varphi_G
\sim 33^\circ$ previously proposed to first
clarify the $R_s$ anomaly~\cite{Liu:2012ib}
and $\varphi_G = (28.1^{+3.9}_{-4.0})^\circ$ recently determined from the improved measurements of $B^0 \to J/\psi (\eta, \eta^\prime)$~\cite{LHCb:2025sgp}.
The $10\%$ variation is used to estimate the theoretical uncertainty, as $\varphi_G$ remains
poorly constrained by both theory and experiment.

\item

For the CKM matrix, we adopt the Wolfenstein parametrization with expansion up to
${\cal O}(\lambda^6)$~\cite{Wolfenstein:1983yz,Descotes-Genon:2017thz} and
the latest parameters~\cite{ParticleDataGroup:2026mpi},
\beq
 A &=& 0.826\;,
 \qquad
 \lambda= 0.22517\;,
 \qquad
 \bar{\rho}= 0.1591\;,
 \qquad
 \bar{\eta} = 0.3523\;.
\eeq

\item

The chiral mass of the pion can be directly
evaluated as $m_0^{\pi_q}=1.93\ \text{GeV}$ with $m_q\equiv \overline{m} =4.725$~MeV.
Note that, the value $m_0^{\pi_q}=1.40\ \text{GeV}$ widely adopted in the literature, e.g., \cite{Charng:2006zj,Kurimoto:2001zj,Keum:2000wi},
arises from the different light-quark masses employed there.
Based on the expressions in Eqs.~(\ref{eq:mqq2}),~(\ref{eq:mss2}) and~(\ref{eq:mG}),
and the parameters in Eq.~(\ref{eq:pref-inputs}), we obtain the pseudoscalar glueball mass
and the chiral masses of the pseudoscalar flavor states $\eta_q$ and $\eta_s$ as
$m_G = 1.61^{+0.04}_{-0.03}$~GeV, $m_0^{\eta_q} = 1.297 \pm 0.300$~GeV, and
$m_0^{\eta_s} = 1.854 \pm 0.003$~GeV, respectively.
\end{itemize}

Employing the newly derived chiral masses $m_0^{\pi_q}$, $m_0^{\eta_q}$, and $m_0^{\eta_s}$,
we can calculate the branching fractions of $B^0 \to J/\psi P$ at next-to-leading order level with iPQCD formalism.
The related numerical results are collected in Table~\ref{tab:BRs}.
The uncertainties are mainly from
(a) the shape parameter $\omega_B = 0.40 \pm 0.04 (0.50 \pm 0.05)$~GeV
for the $B_d^0 (B_s^0)$ meson,
(b) the Gegenbauer moment $a_2 = 0.25 \pm 0.15$ for the pseudoscalar meson $P$,
(c) the $J/\psi$ decay constant $f_{J/\psi} = 0.405 \pm 0.014$~GeV~\cite{Melic:2003bw,Donald:2012ga},
and
(d) the gluonic mixing angle $\varphi_G = 29.6^{\circ} \pm  3^{\circ}$, respectively.
For comparison, the predictions for ${\rm BR}(B^0 \to J/\psi (\eta, \eta^\prime))$ 
with three-state $\eta-\eta^\prime-G$ mixing
in the conventional PQCD framework~\cite{Liu:2012ib} are presented in the third column of Table~\ref{tab:BRs}.
Those currently available data, as provided in PDG2026~\cite{ParticleDataGroup:2026mpi}
and individual experiment such as Belle~\cite{Belle:2023tdz}, Belle-II~\cite{Belle-II:2024hqw}, and LHCb~\cite{LHCb:2024ier,LHCb:2025sgp},
are also collected in the last two columns.

\begin{table}[!htb]
\caption{Branching ratios for the decay $B^0 \rightarrow J/\psi P$
in the iPQCD formalism. 
}
\label{tab:BRs}
\begin{center}
\vspace{-0.2cm}{\footnotesize
\begin{tabular}{c|l|c|c|l}
\hline\hline
Branching ratios & This work & PQCD~\cite{Liu:2012ib}  &Experiments~\cite{Belle:2023tdz,Belle-II:2024hqw,LHCb:2024ier,LHCb:2025sgp}
&PDG2026~\cite{ParticleDataGroup:2026mpi}
\\
\hline
$10^5 \cdot {\rm BR}(B_d^0 \to J/\psi\pi^0)$
& $2.60^{+0.80}_{-0.58}(\omega_B)^{+0.32}_{-0.30}(a_2)\pm 0.18(f_{J/\psi})$
&$-$
& $\begin{array}{l}
                     1.67 \pm 0.14  \ \ {\rm(LHCb)}\\
                     2.00 \pm 0.15  \ \ {\rm(Belle-II)}
                     \end{array}$
&$1.73 \pm 0.09$
\\
\hline
$10^7 \cdot {\rm BR}(B_s^0\rightarrow J/\psi\pi^0)$
&$0.66^{+0.22}_{-0.15}(\omega_B)^{+0.07}_{-0.06}(a_2)^{+0.05}_{-0.04}(f_{J/\psi})^{+0.01}_{-0.01}(\varphi_G)$
&$-$& $ < 121$\ \ (Belle) & $ < 121 $
\\
\hline
$10^6 \cdot {\rm BR}(B_d^0 \to J/\psi\eta)$
&$10.22^{+2.90}_{-2.13}(\omega_B)^{+1.40}_{-1.30}(a_2)^{+2.00}_{-1.73}(\varphi_G)^{+0.72}_{-0.69}(f_{J/\psi})$
&$11.2^{+3.7}_{-2.7}$ & $9.92 \pm 1.01$ & $12.3\pm 1.9$
\\
\hline
$10^6 \cdot {\rm BR}(B_d^0 \to J/\psi\eta^\prime)$
&$6.39^{+1.82}_{-1.34}(\omega_B)^{+0.92}_{-0.82}(a_2)^{+1.70}_{-1.41}(\varphi_G)^{+0.45}_{-0.43}(f_{J/\psi})$
&$6.5^{+2.1}_{-1.6}$ & $5.06 \pm 0.62$ & $5.9 \pm 1.2$
\\
\hline
$10^4 \cdot {\rm BR}(B_s^0 \to J/\psi\eta)$
&$4.20^{+1.40}_{-0.98}(\omega_B)^{+0.44}_{-0.41}(a_2)^{+0.30}_{-0.28}(f_{J/\psi})^{+0.04}_{-0.04}(\varphi_G)$
&$5.14^{+1.95}_{-1.49}$ & $4.58 \pm 0.34$ & $4.45 \pm 0.25$
\\
\hline
$10^4 \cdot {\rm BR}(B_s^0\rightarrow J/\psi\eta^\prime)$
&$3.40^{+1.13}_{-0.79}(\omega_B)^{+0.36}_{-0.33}(a_2)^{+0.24}_{-0.23}(f_{J/\psi})^{+0.15}_{-0.15}(\varphi_G)$
&$3.68^{+1.40}_{-1.06}$ & $3.76 \pm 0.31$  &$3.53 \pm 0.22$
\\
\hline\hline
\end{tabular}}
\end{center}
\end{table}
From the results presented in Table~\ref{tab:BRs}, it is clear that the branching ratios
of $B^0 \to J/\psi P$ predicted in the iPQCD formalism demonstrate good consistency between
theoretical predictions and available measurements within uncertainties, although
the $B_s^0 \to J/\psi \pi^0$ branching ratio appears to be smaller than the preliminary
upper limit by two orders of magnitude.
Furthermore, it can be observed that the branching ratios for decays into $\eta'$ are
more sensitive to the gluonic mixing angle $\varphi_G$ than those for decays into $\eta$.
This implies that the glueball contributes less to the channels involving $\eta$.
Note that, due to the introduction of broken isospin symmetry, a slightly smaller value of
$\varphi_G \sim 29.6^\circ$ is preferred over
$\varphi_G \sim 33^\circ$ in~\cite{Liu:2012ib}.
The numerical results for the branching ratios of $B^0 \to J/\psi \eta$ change slightly
as a result of the introduction of the significantly small
$\pi^0-\eta$ mixing.
This results in the natural consistency of the branching ratios of $B^0 \to J/\psi (\eta, \eta^\prime)$
between the three-state $\eta-\eta^\prime-G$ mixing and the
four-state $\pi^0-\eta-\eta^\prime-G$ one.
The negligible differences in the numerical results
of branching ratios of $B^0 \to J/\psi (\eta, \eta^\prime)$ between the conventional PQCD approach
and the iPQCD formalism adopted in this work are mainly induced by the new Sudakov factor and the
updated input parameters.

The good consistency between theory and experiment for the branching ratios
of $B^0 \to J/\psi P$ is indeed encouraging. However, due to the
large uncertainties induced by various hadronic parameters, the relative
ratios between branching ratios are therefore valuable for providing
more stringent constraints on theoretical predictions in the iPQCD formalism.
These relative ratios have the potential to substantially cancel uncertainties
arising from the same set of hadronic inputs.
Therefore, it is necessary to explore several typical relative ratios in the decay
$B^0 \to J/\psi P$ to verify our four-state $\pi^0-\eta-\eta^\prime-G$ mixing
scheme and the preferred inputs.
\vspace{0.2cm}
\\
\vspace{0.2cm}
{\boldmath (1) $R_d$ and $R_s$}

The ratios $R_d$ and $R_s$ were originally defined to measure the
mixing of the two states $\eta-\eta^\prime$ and subsequently provide the important hints
to the mixing angle $\varphi$. While they are now utilized to explore the involvement of new admixtures,
such as the $\pi^0$ in the mixing of the three states $\pi^0-\eta-\eta^\prime$,
the pseudoscalar glueball in the mixing of the three states $\eta-\eta^\prime-G$,
and so forth.
The predictions of $R_d$
and $R_s$ in the four-state $\pi^0-\eta-\eta^\prime-G$ mixing are read as,
\beq
R_d \equiv
\frac{{\rm BR}(B_d^0\rightarrow J/\psi\eta^\prime)}{{\rm BR}(B_d^0\rightarrow J/\psi\eta)}
&=& \frac{\Phi_d(r_{J/\psi}, r_{\eta^\prime)}}{\Phi_d(r_{J/\psi}, r_\eta)} \cdot
\biggl(\frac{\sin\varphi-\cos\theta\sin\theta_i\Delta_G}{\cos\delta(\cos\varphi+\sin\theta\sin\theta_i\Delta_G)} \biggr)^2 \non
&=& 0.63 \pm 0.04\;,
\label{eq:Rd-th}
\\
R_s \equiv
\frac{{\rm BR}(B_s^0\rightarrow J/\psi\eta^\prime)}{{\rm BR}(B_s^0\rightarrow J/\psi\eta)}
&=& \frac{\Phi_s(r_{J/\psi}, r_{\eta^\prime)}}{\Phi_s(r_{J/\psi}, r_\eta)} \cdot
\biggl(\frac{\cos\varphi-\cos\theta\cos\theta_i \Delta_G}{\cos\delta(-\sin\varphi+\sin\theta\cos\theta_i\Delta_G)} \biggr)^2 \non
&=& 0.81\pm0.04\;,
\label{eq:Rs-th}
\eeq
where the only uncertainty originates from the gluonic mixing angle $\varphi_G$.
The underlying reason is that $B_d^0 \to J/\psi (\eta, \eta^\prime)$ contain
the same transition $B_d^0 \to \eta_q$ while $B_s^0 \to J/\psi (\eta, \eta^\prime)$
involve the same transition $B_s^0 \to \eta_s$. Therefore, the ratios
$R_d$ and $R_s$ are governed primarily by the mixing coefficients.
Clearly, our iPQCD result for $R_s$ in Eq.~(\ref{eq:Rs-th})
is in good agreement with
the LHCb result $0.80 \pm 0.03$ in Eq.~(\ref{eq:Rs-etap-eta-ex}).
The theoretical ratio of $R_d$ in Eq.~(\ref{eq:Rd-th}) is
near the experimental ratio $0.48 \pm 0.06$ (see Eq.~(\ref{eq:Rd-etap-eta-ex})).
Within their uncertainties, the two values
are consistent with each other at the $2 \sigma$ level.
Additionally, in the limit $\delta \rightarrow 0$, these two ratios will reduce to
Eqs.~(13) and (14) in~\cite{Liu:2012ib}.
\vspace{0.2cm}
\\
\vspace{0.2cm}
{\boldmath (2) $R_\eta$ and $R_{\eta^\prime}$}

In fact, these two ratios simultaneously contain information about the $SU(3)$-flavor
symmetry breaking and the mixing angle. They are calculated in the iPQCD formalism
as~\footnote{To derive the error $\delta_X$ associated with a quantity $X = u/v$,
we follow the formula $\delta^2_X = (u^2 \delta^2_v + v^2\delta^2_u)/v^4$,
where $\delta_u (\delta_v)$ represents the uncertainty of $u (v)$.},
\beq
R_{\eta} &\equiv&
\frac{{\rm BR}(B_d^0\rightarrow J/\psi\eta)}{{\rm BR}(B_s^0\rightarrow J/\psi\eta)}
\non
&=& \frac{\tau_{B_d^0}}{\tau_{B_s^0}}
\cdot\frac{\Phi_d(r_{J/\psi}, r_\eta)}{\Phi_s(r_{J/\psi}, r_{\eta})}
\cdot \frac{|A(B_d^0 \to J/\psi \eta_q)|^2}{|A(B_s^0 \to J/\psi \eta_s)|^2}
\cdot \biggl(\frac{\cos\varphi+\sin\theta\sin\theta_i\Delta_G}{-\sin\varphi+\sin\theta\cos\theta_i\Delta_G}\biggr)^2
\non
&=&(2.43^{+1.26}_{-0.98})\times10^{-2}\;,
\\
R_{\eta^\prime} &\equiv&
\frac{{\rm BR}(B_d^0\rightarrow J/\psi\eta^\prime)}{{\rm BR}(B_s^0\rightarrow J/\psi\eta^\prime)}
\non
&=&  \frac{\tau_{B_d^0}}{\tau_{B_s^0}}
\cdot\frac{\Phi_d(r_{J/\psi}, r_{\eta^\prime})}{\Phi_s(r_{J/\psi}, r_{\eta^\prime})}
\cdot \frac{|A(B_d^0 \to J/\psi \eta_q)|^2}{|A(B_s^0 \to J/\psi \eta_s)|^2}
\cdot \biggl(\frac{\sin\varphi-\cos\theta\sin\theta_i\Delta_G}{\cos\varphi-\cos\theta\cos\theta_i \Delta_G}\biggr)^2
\non
&=&(1.88^{+1.04}_{-0.80})\times10^{-2}\;,
\eeq
which are consistent with the experimental measurements
$R_{\eta} = (2.16 \pm 0.18) \times 10^{-2}$ and
$R_{\eta'} = (1.33 \pm 0.14) \times 10^{-2}$~\cite{LHCb:2025sgp}
correspondingly within uncertainties.
Furthermore, two additional relative ratios are defined for near-future measurements
in the Belle-II and LHCb experiments as follows,
\beq
R_{d\eta's\eta} &\equiv&
\frac{{\rm BR}(B_d^0\rightarrow J/\psi\eta')}{{\rm BR}(B_s^0\rightarrow J/\psi\eta)}
\non
&=& \frac{\tau_{B_d^0}}{\tau_{B_s^0}}
\cdot\frac{\Phi_d(r_{J/\psi}, r_{\eta^\prime})}{\Phi_s(r_{J/\psi}, r_{\eta})}
\cdot \frac{|A(B_d^0 \to J/\psi \eta_q)|^2}{|A(B_s^0 \to J/\psi \eta_s)|^2}
\cdot \biggl(\frac{\sin\varphi-\cos\theta\sin\theta_i\Delta_G}{\cos\delta(-\sin\varphi+\sin\theta\cos\theta_i\Delta_G)}\biggr)^2
\non
&=&(1.52^{+0.84}_{-0.65})\times10^{-2}\;,
\\
R_{d\eta s\eta'} &\equiv&
\frac{{\rm BR}(B_d^0\rightarrow J/\psi\eta)}{{\rm BR}(B_s^0\rightarrow J/\psi\eta')}
\non
&=& \frac{\tau_{B_d^0}}{\tau_{B_s^0}}
\cdot\frac{\Phi_d(r_{J/\psi}, r_{\eta})}{\Phi_s(r_{J/\psi}, r_{\eta^\prime})}
\cdot \frac{|A(B_d^0 \to J/\psi \eta_q)|^2}{|A(B_s^0 \to J/\psi \eta_s)|^2}
\cdot \biggl(\frac{\cos\delta(\cos\varphi+\sin\theta\sin\theta_i\Delta_G)}{\cos\varphi-\cos\theta\cos\theta_i \Delta_G}\biggr)^2
\non
&=&(3.01^{+1.57}_{-1.21})\times10^{-2} \;.
\eeq
In fact, they satisfy the simple relations such as $R_{d\eta^\prime s\eta} =R_{\eta}\cdot R_{d}
= R_{\eta^\prime} \cdot R_s$
and $R_{d\eta s\eta'}=R_{\eta}/R_s = R_{\eta^\prime}/R_d$.
Moreover, these two ratios can be used to properly measure the violation of $SU(3)$-flavor symmetry
under the assumptions of exact isospin symmetry and zero mixing of pseudoscalar glueball component.
\vspace{0.2cm}
\\
\vspace{0.2cm}
{\boldmath (3) $R_{\eta\phi}$ and $R_{\eta^\prime\phi}$}

Experimentally, the decay $B_s^0 \rightarrow J/\psi\phi$ is typically employed as the normalization channel
for determining the absolute branching fractions in various $B_s^0$-meson decays~\cite{LHCb:2025sgp}.
Its branching ratio has been evaluated at next-to-leading order level in the iPQCD formalism~\cite{Yao:2022zom}, with the value
\beq
{\rm BR}(B_s^0\rightarrow J/\psi\phi)&=& (1.07^{+0.33}_{-0.29})\times10^{-3}\;.
\eeq
in which various errors from different inputs have been added in quadrature.
Then the ratios $R_{\phi\eta}$ and $R_{\phi\eta'}$ are obtained
in the iPQCD formalism as follows,
\beq
R_{\eta\phi} &\equiv&
\frac{{\rm BR}(B_s^0 \to J/\psi\eta)}{{\rm BR}(B_s^0 \to J/\psi\phi)}
\non
&=& \frac{\Phi_s(r_{J/\psi}, r_\eta)}{\Phi_s(r_{J/\psi}, r_\phi)}
\cdot \frac{|A(B_s^0 \to J/\psi \eta_s)|^2}{|A(B_s^0 \to J/\psi \phi)|^2}
\cdot \biggl(\cos\delta(-\sin\varphi+\sin\theta\cos\theta_i\Delta_G)\biggr)^2 \non
&=&(3.93^{+1.85}_{-1.24})\times 10^{-1}\;,
\\
R_{\eta^\prime\phi} &\equiv&
\frac{{\rm BR}(B_s^0 \to J/\psi\eta^\prime)}{{\rm BR}(B_s^0 \to J/\psi\phi)}
\non
&=& \frac{\Phi_s(r_{J/\psi}, r_{\eta^\prime})}{\Phi_s(r_{J/\psi}, r_\phi)}
\cdot \frac{|A(B_s^0 \to J/\psi \eta_s)|^2}{|A(B_s^0 \to J/\psi \phi)|^2}
\cdot \biggl(\cos\varphi-\cos\theta\cos\theta_i \Delta_G\biggr)^2
\non
&=&(3.18^{+1.50}_{-1.20})\times10^{-1}\;,
\eeq
which are compatible with the current data
$R_{\eta\phi} =(4.50\pm0.25)\times10^{-1}$
and $R_{\eta^\prime\phi} =(3.70\pm0.25)\times10^{-1}$ shown in Eqs.~(\ref{eq:Rs-etaphi-ex})
and (\ref{eq:Rs-etapphi-ex}), respectively.
\vspace{0.2cm}
\\
\vspace{0.2cm}
{\boldmath (4) $R_0$}

The branching ratio of $B_d^0 \to J/\psi \pi^0$ computed in the iPQCD formalism
is read as
\beq
{\rm BR}(B_d^0 \to J/\psi\pi^0)&=& (2.60^{+0.88}_{-0.68}) \times10^{-5} \;,
\eeq
where various uncertainties from different sources have been added in quadrature.
Note that this large branching ratio arises from the newly derived chiral mass
of the pion, which has a significantly large value of $1.93$~GeV and is a bit
larger than the widely
adopted $1.4$~GeV in the literature. Nevertheless, it remains consistent with
the Belle-II measurements~\cite{Belle-II:2024hqw} within large uncertainties.
Then, similar to the definition proposed by LHCb~\cite{LHCb:2025sgp}, the ratio
derived from the iPQCD branching ratios of $B_d^0 \to J/\psi \eta$
and $B_d^0 \to J/\psi \pi^0$ is presented as,
\beq
R_0^{\rm Theo} &\equiv&
\frac{\Phi_d(r_{J/\psi}, r_\pi)}{\Phi_d(r_{J/\psi}, r_\eta)} \cdot
\frac{{\rm BR}(B_d^0 \to J/\psi \eta)}{{\rm BR}(B_d^0 \to J/\psi \pi^0)}
\non
&=& \frac{|A(B_d^0 \to J/\psi \eta_q)|^2}{|A(B_d^0 \to J/\psi \pi_q^0)|^2}
\cdot \biggl(-(\cos\varphi+\sin\theta\sin\theta_i\Delta_G)\biggr)^2
\non
&=& 0.41^{+0.21}_{-0.16}\;.
\eeq
which is basically consistent with $R_0^{\rm Exp} = 0.66 \pm 0.08$ shown
in Eq.~(\ref{eq:R0-pieta-d}).
The deviation is mainly induced by a small but non-vanishing glueball
admixture in the $\eta$ meson, although this admixture is expected to be negligible,
see, e.g.,~\cite{Escribano:2009jti,Jiang:2022ffl}.
The $\eta-G$ mixing introduces an additional suppressed factor.
Notably, in the derivation of $R_0^{\rm Exp}$, 
the branching ratio for $B_d^0 \to J/\psi \pi^0$ quoted from PDG2024~\cite{ParticleDataGroup:2024cfk} 
is significantly smaller than that obtained in this work.

Given the global consistency observed between the aforementioned
theoretical predictions and experimental results for the relevant observables,
we are encouraged to investigate the decay $B_s^0 \to J/\psi
\pi^0$ and make more reliable predictions in the iPQCD formalism.
From Table~\ref{tab:BRs}, the branching ratio of $B_s^0 \to J/\psi \pi^0$ in the iPQCD
formalism is read as,
\beq
{\rm BR}(B_s^0 \to J/\psi\pi^0)&=& (0.66^{+0.23}_{-0.17}) \times 10^{-7}\;,
\label{eq:BR-delta-qm}
\eeq
where all uncertainties from various sources have been combined in quadrature.
Note that this value is evaluated under the condition of the $\pi^0-\eta$ mixing angle
arising solely from the violation of isospin symmetry due to $m_u \neq m_d$.
Although this iPQCD prediction is slightly small in the order of $10^{-7}$ within uncertainties,
it remains consistent with the preliminary upper limit shown in Eq.~(\ref{eq:psipi0-s})
and also with the result from data analysis~\cite{Andreichikov:2019uoa}.

While we are aware that the violation of isospin symmetry does not originate solely from the
unequal masses of the $u$ and $d$ quarks, as implied by the decays $\psi^\prime \to
J/\psi (\pi^0, \eta)$. Phenomenologically, a slightly large value of $\delta=0.0228_{-0.0016}^{+0.0015}$~rad~\cite{Li:2020ylu}
has indeed been extracted from the ratio of the branching fractions of the $\eta'\to\pi^+\pi^-\pi^0$
and $\eta'\to\pi^+\pi^-\eta$ decays, together with the precise measurements in BESIII experiments.
Then the consequent branching ratio of $B_s^0 \to J/\psi \pi^0$ can be read as,
\beq
{\rm BR}(B_s^0\to J/\psi\pi^0)
&= & (2.25^{+0.86}_{-0.67})\times 10^{-7}\;.
\eeq
which is consistent with the theoretical result in Eq.~(\ref{eq:BR-delta-qm})
and the current upper limit in Eq.~(\ref{eq:psipi0-s}) within uncertainties.
However, it appears that these two results are still below a newly established lower bound, namely,
${\rm BR}(B_s^0 \rightarrow J/\psi \pi^0) \geq 9 \times 10^{-7}$~\cite{Ligeti:2025xbk}.
This lower bound was derived theoretically by combining $SU(3)$-flavor symmetry, isospin relations,
and the available experimental inputs on the decays of $B \to J/\psi (\pi, K)$
from recent LHCb and Belle-II experiments.
This lower bound may be weakened by $SU(3)$ symmetry breaking effects.
At $2\sigma$, as concluded in~\cite{Ligeti:2025xbk},
there is as yet no lower bound.

\begin{figure}[!htb]
\centering
\begin{tabular}{l}
\includegraphics[width=0.5\textwidth]{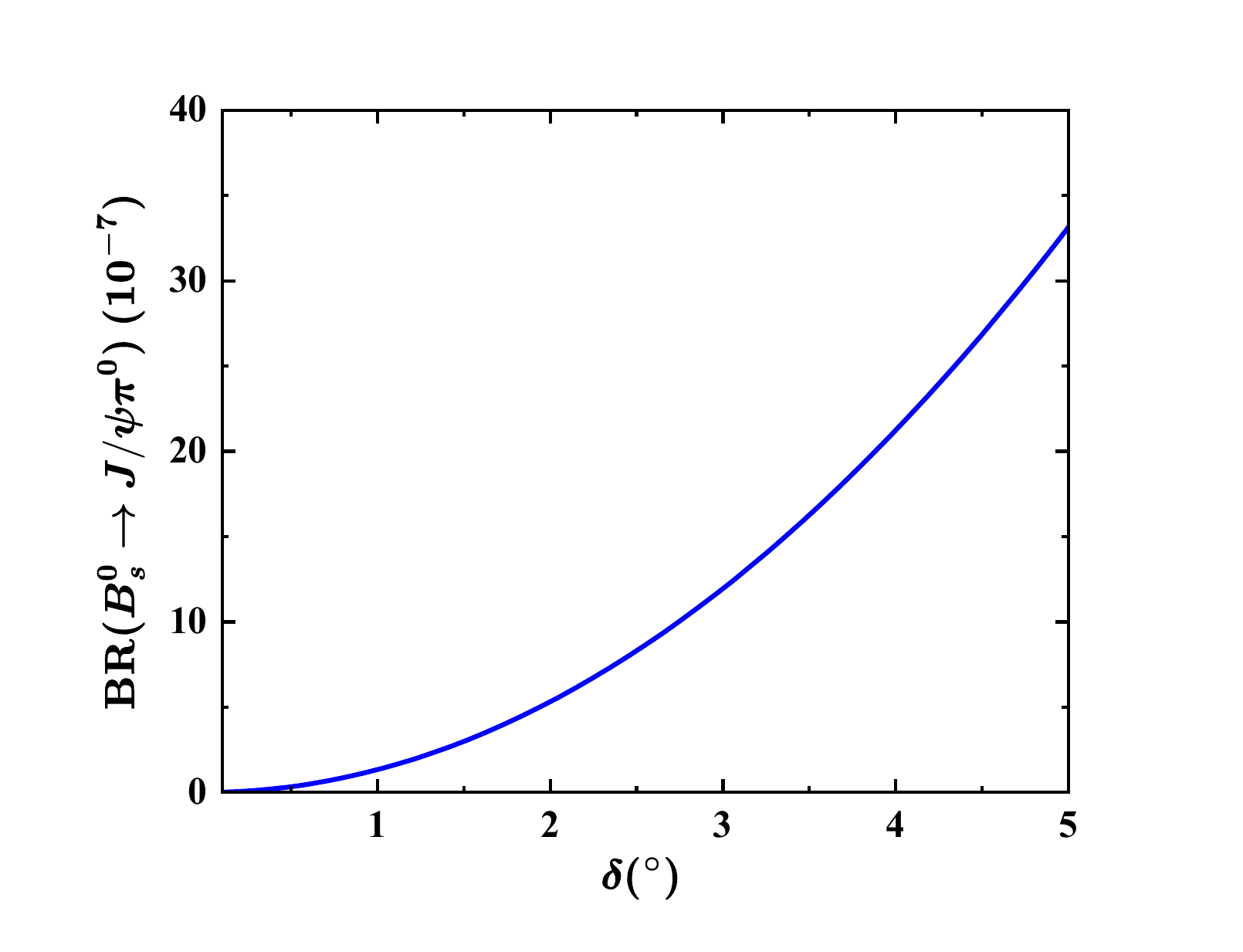}
\end{tabular}
\vspace{-0.5cm}
\caption{Sensitivity of ${\rm BR}(B_s^0\to J/\psi \pi^0)$ to the
violation of isospin symmetry, i.e., the angle $\delta$ of the
$\pi^0-\eta$ mixing. }
\label{fig:fig3}
\end{figure}

According to Eq.~(\ref{eq:DA-bs2pi}), it is clear that the decay amplitude of
$B_s^0 \to J/\psi \pi^0$ is proportional to $\sin\delta$. Meanwhile, $\delta$
quantifies the magnitude of isospin symmetry violation, which is typically
small and negligible. Inspired by the knowledge of
harmonic oscillation, we further consider the range $0.1^\circ \le \delta \le 5.0^\circ$
to analyze the sensitivity of the branching ratio of $B_s^0 \to J/\psi \pi^0$
to the $\pi^0-\eta$ mixing angle, as shown in Fig.~\ref{fig:fig3}.
From the curve in Fig.~\ref{fig:fig3}, one can find that the branching
fraction can reach
the order of $10^{-6}$ with $\delta$ approaching to $3^\circ$, i.e.,
$0.0524$~rad. This indicates that if the branching ratio of
$B_s^0 \to J/\psi \pi^0$ agrees well with both the theoretical
lower bound and the experimental upper limit simultaneously,
there would be a considerable isospin symmetry breaking,
approximately four times that arising solely from the unequal
masses of $m_u$ and $m_d$.

In fact, there exist another two mixing schemes involving the mixing of
$\pi^0-\eta$ in the literature, that is, the
four-state ``$\pi^0-\eta-\eta^\prime-\eta_c$" mixing proposed by
Peng-Ma~\cite{Peng:2011ue} and the four-state ``$\pi^0-\eta-\eta^\prime-X$"
mixing derived by Escribano-Royo~\cite{Escribano:2026qnj}.
To explore their contributions to the branching ratio of $B_s^0 \to J/\psi
\pi^0$, we naively perform numerical calculations on the observables of $B^0 \to
J/\psi P$ utilizing the mixing coefficients in these two schemes,
with the decay amplitudes
derived in the iPQCD formalism.
For simplicity, we quote the central values of the matrix elements with best
fitting from experiments for clarifications, specifically,
\begin{itemize}
\item{ $\pi^0-\eta-\eta^\prime-G$}
\beq
    \left(\begin{array}{c}
        |\pi^0\rangle\\
        |\eta\rangle\\
        |\eta'\rangle\\
        |G\rangle
    \end{array}\right)
    &=&
    \left(\begin{array}{rrrr}
        0.9999 &  -0.0087 &   0.0086 &  -0.0012\\
        0.0123 &   0.7067 &  -0.7007 &   0.0976\\
          0    &   0.5814 &   0.6538 &   0.4842\\
          0    &  -0.4031 &  -0.2854 &   0.8695
    \end{array}\right)
    \left(\begin{array}{c}
        |\pi_q^0\rangle\\
        |\eta_q\rangle\\
        |\eta_s\rangle\\
        |g\rangle
    \end{array}\right)\;.
\label{eq:ZLL}
\eeq
Note, again, that the two zero elements in the lower-left corner are
attributed to the neglect of highly small $\pi_q^0-\eta^\prime$ mixing~\cite{Chao:1989yp,Miller:1990iz}
and $\pi_q^0-G$ mixing~\cite{Li:2020ylu}, respectively.

\item{ $\pi^0-\eta-\eta^\prime-\eta_c$}
\beq
    \left(\begin{array}{c}
        |\pi^0\rangle\\
        |\eta\rangle\\
        |\eta'\rangle\\
        |\eta_c\rangle
    \end{array}\right)
    &=&
    \left(\begin{array}{rrrr}
        0.9895  &  0.0552 &  -0.1119 &  0.0342\\
       -0.1082  &  0.8175 &  -0.5614 & -0.0259\\
        0.0590  &  0.5696 &   0.8160 &  0.0452\\
       -0.0395  & -0.0065 &  -0.0478 &  0.9960
    \end{array}\right)
    \left(\begin{array}{c}
        |\pi_q^0\rangle\\
        |\eta_q\rangle\\
        |\eta_s\rangle\\
        |\eta_{c0}\rangle
    \end{array}\right)\;,
\label{eq:PM}
\eeq
where $|\eta_{c0}\rangle$ denotes the unmixed charmonium state.

\item{ $\pi^0-\eta-\eta^\prime-X$}
\beq
    \left(\begin{array}{c}
        |\pi^0\rangle\\
        |\eta\rangle\\
        |\eta^\prime\rangle\\
        |X\rangle
    \end{array}\right)
    &=&
    \left(\begin{array}{rrrr}
        0.9963 & -0.0075 &  0.0119 & 0.0936\\
       -0.0154 &  0.6811 & -0.6666 & 0.3028\\
       -0.0375 &  0.5705 &  0.7424 & 0.3513\\
       -0.0854 & -0.4601 & -0.0678 & 0.8812
    \end{array}\right)
    \left(\begin{array}{c}
        |\pi_q^0\rangle\\
        |\eta_q\rangle\\
        |\eta_s\rangle\\
        |X_0\rangle
    \end{array}\right)\;,
\label{eq:ER}
\eeq
where $|X_0\rangle$ is an additional isoscalar pseudoscalar state without making any assumption about its
microscopic nature or its flavor structure \footnote{Based on the same mixing scheme,
an independent global analysis incorporating the $B \to J/\psi P$
data has very recently become available~\cite{Klempt:2026hkj}. While
$X_0$ is tentatively interpreted as a gluonic component of the $\eta^\prime$,
most naturally associated with the axial anomaly.
}.
\end{itemize}
\begin{table}[!!htb]
\caption{Branching ratios of $B^0 \to J/\psi P$ in three different schemes
with four-state mixing: $\pi^0-\eta-\eta^\prime-G$,
$\pi^0-\eta-\eta^\prime-\eta_c$, and $\pi^0-\eta-\eta^\prime-X$, respectively.}
\label{tab:BR-3schemes}
\begin{center}
\vspace{-0.3cm}{\footnotesize
\begin{tabular}{c|c|c|c|c|c}
\hline\hline
Branching ratios &
$\pi^0-\eta-\eta^\prime-G$
& $\pi^0-\eta-\eta^\prime-\eta_c$
& $\pi^0-\eta-\eta^\prime-X$
&Experiments~\cite{Belle:2023tdz,Belle-II:2024hqw,LHCb:2024ier,LHCb:2025sgp}
&PDG2026~\cite{ParticleDataGroup:2026mpi}
\\
\hline \hline
$10^5 \cdot {\rm BR}(B^0_d\rightarrow J/\psi\pi^0)$
& $2.60^{+0.88}_{-0.68}$ & $2.55^{+0.86}_{-0.67}$ & $2.58^{+0.87}_{-0.68}$
& $\begin{array}{l}
                     1.67 \pm 0.14  \ \ {\rm(LHCb)}\\
                     2.00 \pm 0.15  \ \ {\rm(Belle-II)}
                     \end{array}$
&$1.73 \pm 0.09$
\\
\hline
$10^7 \cdot {\rm BR}(B^0_s\rightarrow J/\psi\pi^0 )$
& $0.66^{+0.23}_{-0.17} (2.25^{+0.86}_{-0.67})$ & $110.90^{+39.45}_{-29.95}$ & $1.25^{+0.45}_{-0.33}$
& $ < 121$\ \ (Belle) & $ < 121 $
\\
\hline
$10^6 \cdot {\rm BR}(B^0_d\rightarrow J/\psi\eta)$
&$10.22^{+3.86}_{-3.11}$ & $13.68^{+5.22}_{-4.15}$ & $9.49^{+3.62}_{-2.88}$
& $9.92 \pm 1.01$ & $12.3\pm 1.9$
\\
\hline
$10^6 \cdot {\rm BR}(B^0_d\rightarrow J/\psi\eta^\prime)$
& $6.39^{+2.69}_{-2.15}$ & $6.13^{+2.58}_{-2.06}$ & $6.15^{+2.59}_{-2.07}$
& $5.06 \pm 0.62$ & $5.9 \pm 1.2$
\\
\hline
$10^4 \cdot {\rm BR}(B^0_s\rightarrow J/\psi\eta)$
& $4.20^{+1.50}_{-1.10}$ & $2.69^{+0.90}_{-0.71}$ & $3.80^{+1.36}_{-1.00}$
 & $4.58 \pm 0.34$ & $4.45 \pm 0.25$
\\
\hline
$10^4 \cdot {\rm BR}(B^0_s\rightarrow J/\psi\eta^\prime)$
&$3.40^{+1.22}_{-0.90}$ & $5.30^{+1.90}_{-1.40}$ & $4.38^{+1.57}_{-1.16}$
& $3.76 \pm 0.31$  &$3.53 \pm 0.22$
\\
\hline\hline
\end{tabular}}
\end{center}
\end{table}

The branching ratios in association with several relative ratios for
$B^0 \rightarrow J/\psi P$ in three
different mixing schemes are given in Tables~\ref{tab:BR-3schemes} and
\ref{tab:RR-3schemes}, respectively.
All uncertainties from various sources have been added in quadrature.
Based on these results, some remarks are in order.
\begin{itemize}
\item
With regard to the branching ratios, the theoretical results with three
different mixing schemes are basically consistent with the currently available
data or upper limit within large uncertainties, except for that of
$B_s^0 \to J/\psi \eta$ in the $\pi^0-\eta-\eta^\prime-\eta_c$ scheme.

\item
With respect to the decays $B_s^0 \to J/\psi (\eta, \eta^\prime)$,
it is clear that the results evaluated in both the
$\pi^0-\eta-\eta^\prime-\eta_c$ and $\pi^0-\eta-\eta^\prime-X$ schemes
do not alter the pattern, namely ${\rm BR}(B_s^0 \to J/\psi \eta)
< {\rm BR}(B_s^0 \to J/\psi \eta^\prime)$, in the standard two-state
$\eta-\eta^\prime$ mixing, though the branching ratios
in the latter scheme are closer to each other.

\item
Moreover, regarding the branching
ratio of $B_s^0 \to J/\psi \pi^0$, the values obtained in both the
$\pi^0-\eta-\eta^\prime-G$ and $\pi^0-\eta-\eta^\prime-X$ schemes
are comparable to
each other. However, they are significantly smaller than that computed in the
$\pi^0-\eta-\eta^\prime-\eta_c$ scheme by two orders of magnitude.
It can be directly
observed from the corresponding mixing coefficients $0.0123$ in
Eq.~(\ref{eq:ZLL}), $-0.1082$ in Eq.~(\ref{eq:PM}), and $-0.0154$ in Eq.~(\ref{eq:ER}),
respectively.

\begin{table}[!!htb]
\caption{Same as Table~\ref{tab:BR-3schemes} but for relative ratios.}
\label{tab:RR-3schemes}
\begin{center}
\vspace{-0.1cm}{\footnotesize
\begin{tabular}{c|c|c|c|c}
\hline\hline
Relative ratios &
$\pi^0-\eta-\eta^\prime-G$
& $\pi^0-\eta-\eta^\prime-\eta_c$
& $\pi^0-\eta-\eta^\prime-X$
& LHCb data~\cite{LHCb:2025sgp}
\\
\hline \hline
$R_d$
& $0.63 \pm 0.04$ & $0.45$ & $0.65$ & $0.48 \pm 0.06$
\\
\hline
$R_s$
& $0.81 \pm 0.04$ & $1.97$ & $1.15$ & $0.80\pm0.03$
\\
\hline
$10^{2}\cdot R_\eta$
& $2.43^{+1.26}_{-0.98}$ & $5.09^{+2.58}_{-2.05}$ & $2.50^{+1.31}_{-1.00}$ & $2.16\pm0.18$
\\
\hline
$10^{2}\cdot R_{\eta^\prime}$
& $1.88^{+1.04}_{-0.80}$ & $1.16^{+0.64}_{-0.49}$ & $1.40^{+0.78}_{-0.60}$ & $1.33\pm0.14$
\\
\hline
$10 \cdot R_{\eta\phi}$
& $3.93^{+1.85}_{-1.24}$ & $2.51^{+1.14}_{-0.95}$ & $3.55^{+1.68}_{-1.34}$ & $4.50\pm0.25$
\\
\hline
$10 \cdot R_{\eta^\prime\phi}$
& $3.18^{+1.50}_{-1.20}$ & $4.95^{+2.34}_{-1.87}$ & $4.09^{+1.94}_{-1.55}$ & $3.70\pm0.25$
\\
\hline\hline
\end{tabular}}
\end{center}
\end{table}

\item
The uncertainties from the hadronic inputs in the relative ratios
$R_d$ and $R_s$ could be canceled to a greatest extent,
see Eqs.~(\ref{eq:Rd-th}) and (\ref{eq:Rs-th}) for detail.
Therefore, the values of $R_d$ and $R_s$ can serve as objective probes to
test the reliability of the mixing pattern. In particular, $R_s$ shall
be the most suitable one. From the results presented in Table~\ref{tab:RR-3schemes},
the value $R_s = 1.97$ from the $\pi^0-\eta-\eta^\prime-\eta_c$ scheme does not appear to be favored by
recent measurements at the LHCb detector. Additionally, the value
$R_s =1.15$ from the $\pi^0-\eta-\eta^\prime-X$ scheme also seems
challenging to interpret in light of the current data.

\item
Note that the elements in the mixing matrices proposed by Peng-Ma and
Escribano-Royo are fitted only from the radiative decays of $P \to V\gamma$
and $V \to P\gamma$. The proposed mixing schemes should be extended to
other types of decays to further enhance their universality. Consequently,
the four-state $\pi^0-\eta-\eta^\prime-G$ mixing scheme proposed in this work
requires further application to charmless $B^0$-meson decays, which are rich
in data, to test its reliability. Moreover, it should be applied to
charmed $B^0$-meson
decays to predict more observables for testing and ensuring its universality.
The results will be published elsewhere.
\end{itemize}
\begin{figure}[!htb]
\centering
\begin{tabular}{l}
\includegraphics[width=0.5\textwidth]{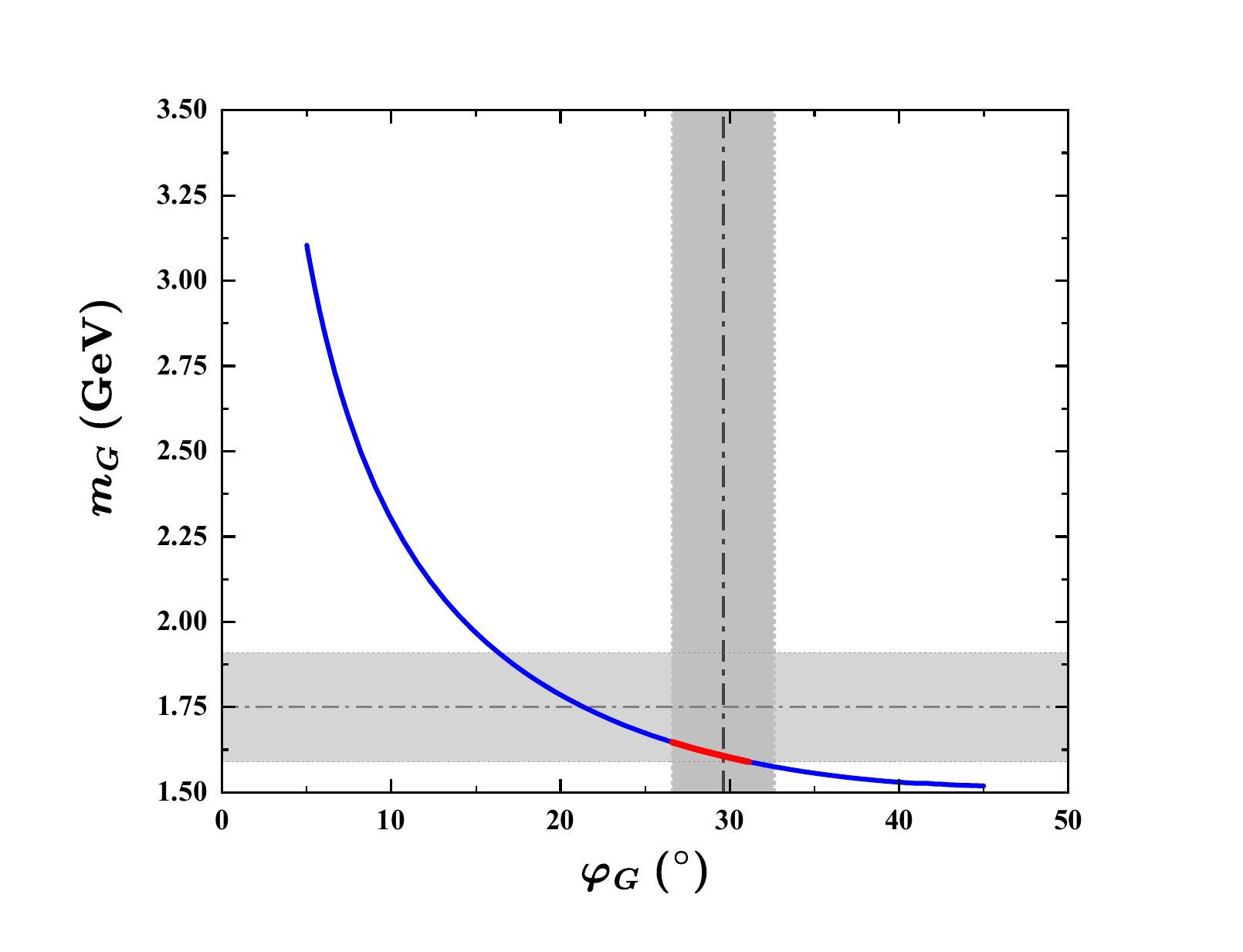}
\end{tabular}
\vspace{-0.6cm}
\caption{Pseudoscalar glueball mass $m_G$ as a function of the gluonic mixing
angle $\varphi_G$.
}
\label{fig:fig4}
\end{figure}

Last but not least, using the relation in Eq.~(\ref{eq:mG}),
the pseudoscalar glueball mass
$m_G$ can be determined. To see the sensitivity of $m_G$ to gluonic mixing angle
$\varphi_G$, we depict the curve
in Fig.~\ref{fig:fig4}.
The blue-solid curve describes the behavior of $m_G$ with the variation
of gluonic mixing angle $\varphi_G \in [5^\circ,45^\circ]$.
The vertical dash-dotted line with shaded band marks our determination of
$m_G = 1.61^{+0.04}_{-0.03}$~GeV at $\varphi_G=(29.6 \pm 3)^\circ$ with
the quenched lattice QCD parameter $G_g=-0.062$~GeV$^3$.
And the thick red segment on the solid curve highlights the overlap of our prediction
with dispersive analysis $m_G= (1.75 \pm 0.16)$~GeV~\cite{Li:2021gsx}
shown as the horizontal shaded band.
It implies that $\eta(1760)$ may be a preferred pseudoscalar glueball candidate.
The figure also indicates that the lightest pseudoscalar
glueball predicted in quenched lattice QCD requires a large $|G_g|$
and a small $\varphi_G$ simultaneously.
Additionally, with $G_g = - 0.062\ {\rm GeV^3}$, $m_G$ running over the suggested
range of $\varphi_G$ never falls below $1.5$~GeV, in agreement with the
conclusion given in~\cite{Qin:2017qes}.
Finally, careful analyses indicate that a somewhat larger $\delta$ and
a slightly smaller $\varphi_G$ are favored phenomenologically by the nontrivial constraints from
various observables of $B^0 \to J/\psi P$ and quenched Lattice QCD
calculations of the lightest pseudoscalar glueball.

\section{Conclusions and Summary} \label{sec:summary}

In summary, motivated by the experimental upper bound for the rare decay $B^0_s\rightarrow J/\psi \pi^0$
and the possibly sizable pseudoscalar glueball component in the pseudoscalar mesons $\eta$ and $\eta^\prime$,
we performed a thorough study of the decay
$B^0 \to J/\psi P$ with extending the standard two-state
$\eta-\eta'$ mixing to the four-state $\pi^0-\eta-\eta'-G$ mixing
system in the iPQCD formalism at the known next-to-leading order level.
Abiding by the nontrivial constraints from experimental measurements
of various observables with good precision, we determined
the values of several input parameters such as the chiral masses $m_0^P$,
the gluonic mixing angle $\varphi_G$, as well as the pseudoscalar glueball mass
$m_G$. Our main conclusions are summarized as follows:

(1) The global consistency between theory and experiment on the branching ratios associated with the relative ratios
of $B^0 \to J/\psi P$ can be achieved within uncertainties, when the isospin-symmetry breaking arising from
$m_u \neq m_d$ and the gluonic mixing angle $\varphi_G = 29.6^\circ$ are included.

(2) The branching fraction of the rare decay $B_s^0\to J/\psi\pi^0$ is predicted as $(0.66^{+0.23}_{-0.17}) \times 10^{-7}$
with $\delta = 0.0123$~rad solely from $m_u \neq m_d$ and $(2.25^{+0.86}_{-0.67}) \times 10^{-7}$ with $\delta = 0.0228$~rad
extracted from the BESIII data for the decays $\eta^\prime \to \pi^+\pi^- (\pi^0, \eta)$. These two values are consistent
with the current upper limit $1.21 \times 10^{-5}$ experimentally, while a bit smaller than the lower bound $9 \times 10^{-7}$
theoretically.

(3) The ratio $R_s$ can serve as the most suitable probe to test the reliability of different mixing patterns.
The comparisons on the results of branching ratios and typical relative ratios of $B^0 \to J/\psi P$ obtained
in three different mixing schemes, namely, $\pi^0-\eta-\eta^\prime-G$, $\pi^0-\eta-\eta^\prime-\eta_c$,
and $\pi^0-\eta-\eta^\prime-X$, indicate that the latter two ones seem challenging to interpret the data of $R_s$.
The four-state $\pi^0-\eta-\eta^\prime-G$ mixing proposed in this work shall be extended to charmless and charmed
$B$-meson decays to ensure its universality.

(4) Based on the nontrivial constraints on various observables of $B^0 \to J/\psi P$ in
the $\pi^0-\eta-\eta^\prime-G$ mixing scheme, the pseudoscalar glueball mass is extracted as
$m_G= 1.61^{+0.04}_{-0.03}$~GeV, which is basically consistent with $\eta(1760)$, a pseudoscalar
glueball candidate preferred by dispersive analysis. Careful analyses reveal that a somewhat
larger isospin-symmetry breaking $\delta$ and a slightly smaller gluonic mixing angle $\varphi_G$
are favored phenomenologically by the increasingly precise data for various observables of
$B^0 \to J/\psi P$ and
quenched Lattice QCD calculations of the lightest pseudoscalar glueball.


\begin{acknowledgments}
The authors are very grateful to Professor Hsiang-nan~Li for
his enlightening discussions, as well as reading the manuscript.
Thank Emilio~Royo for the interesting comments.
This work is supported by the National Natural Science
Foundation of China under Grants Nos.~11875033 and 12335003, and
by the Project of Jiangsu Normal University (JSNUGZL2026087).
J.Z. is supported by Postgraduate Research $\&$ Practice Innovation Program of Jiangsu Normal
University (2025XKT0771).
\end{acknowledgments}

\medskip
\noindent{\bf Data Availability Statement}. Correspondence and reasonable requests for data should
be addressed to J.Z. or X.L.

\medskip
\noindent{\bf Declaration of Competing Interest}.
The authors declare no competing interests.






\end{CJK*}
\end{document}